\documentclass[aps,pre,reprint,superscriptaddress,amsmath,amssymb,longbibliography,floatfix]{revtex4-2}
\usepackage[T1]{fontenc}\usepackage{lmodern}
\usepackage{graphicx,booktabs,xcolor,bm}
\newcommand{\dTh}{\Delta\hat T}
\newcommand{\tfit}{\tau_{\rm fit}}
\newcommand{\tint}{\tau_{\rm int}}
\newcommand{\Leff}{L_{\rm eff}}
\newcommand{\mm}{\mathsf{m}^{02}}
\begin{document}
\title{Temperature relaxation between two ion species of comparable mass: molecular dynamics from weak to strong coupling}
\author{Jawon Jo}
\affiliation{Division of Advanced Nuclear Engineering, Pohang University of Science and Technology, Pohang, Republic of Korea}
\author{Jeong-Young Ji}
\email{Corresponding author: j.y.ji@snu.ac.kr}
\affiliation{Nuclear Research Institute for Future Technology and Policy, Seoul National University, Seoul, Republic of Korea}
\affiliation{Department of Physics, Utah State University, Logan, Utah, USA}
\author{Min Uk Lee}
\email{Corresponding author: min.uk.lee@mju.ac.kr}
\affiliation{Division of Semiconductor Engineering, Myongji University, Yongin, Republic of Korea}
\date{\today}
\begin{abstract}
We use molecular dynamics (MD) to determine how the mass ratio and the choice of the initially hotter species affect the temperature relaxation between two ion species of equal charge and number density. The ions interact through the bare Coulomb potential in a uniform neutralizing background. We study mass ratios of 1, 2, 4, and 16 at coupling strengths $\Gamma = 0.1$, 0.5, and 2.5, with an initial temperature ratio of 2 and either species initially hotter. The relaxation time, defined as the time integral of the normalized temperature difference, is shorter than that of the effective potential theory (EPT) evaluated without the modified-Enskog factor: the ratio of the two decreases from 0.83 to 0.95 at $\Gamma = 0.1$ to 0.47 to 0.64 at $\Gamma = 2.5$ and is smallest at mass ratios 1 and 2. At all three couplings, the relaxation is slower when the lighter species is initially hotter, and at mass ratios 2 and 4 EPT underestimates this asymmetry. At $\Gamma = 0.1$, where a description by binary collisions is valid, we compare MD with a Boltzmann calculation whose collision strength is taken from a separate MD measurement of the friction between the species. In this calculation, the deformation of the velocity distributions lengthens the relaxation. MD relaxes faster than the calculation; the difference has the size and the dependence on the mass ratio of a first-order estimate of dynamic screening, and the MD times lie within 7\% of those of the same calculation with Maxwellian distributions. At $\Gamma = 2.5$, the relaxation is not exponential and is accompanied by an exchange between kinetic and potential energy. A table and an interpolation formula give the relaxation time in physical units, with an estimated accuracy of 10 to 15\% within their range of applicability.
\end{abstract}
\maketitle

\section{Introduction}
When two species of a plasma have different temperatures, Coulomb collisions between them equalize the temperatures. The rate of this process enters the modeling of inertial-fusion capsules \cite{rinderknecht18,glosli08}, laser-produced dense plasmas \cite{dharma98,vorberger09}, and ultracold neutral plasmas \cite{killian07,silvestri21,sprenkle22}, and it has been used to test kinetic theories of collisions \cite{benedict12,glosli08,dd08}. The classical description is the Landau--Spitzer rate \cite{landau36,spitzer62}, which assumes that each species keeps a Maxwellian velocity distribution and which contains the Coulomb logarithm. Extensions to moderate and strong coupling replace the logarithm by a quantity computed from binary collisions in a screened or effective potential \cite{gms02,bd13,bd14,sm16} or from the dielectric response of the plasma \cite{dd09,vorberger09,dharma98,benedict12}. At weak coupling, Brown, Preston, and Singleton calculated the energy exchange rate including the constant that accompanies the logarithm, so that no cutoff has to be chosen \cite{bps05,bs09}.

Molecular dynamics (MD) simulations provide reference data for these theories without assumptions about the collisions. Most of them address electrons and ions, that is, widely separated masses \cite{glosli08,dd08,benedict12,benedict17}. Two like-charged species, which cannot recombine, have been simulated with the bare Coulomb interaction and a neutralizing background for mass ratios of 5 and larger with the light species initially hot \cite{dd08,lavrinenko24}. Ions of comparable mass have been studied in binary Yukawa mixtures, in which the two temperatures result from disorder-induced heating \cite{silvestri21,sprenkle22}. For like-charged species with the bare Coulomb interaction, these simulations thus cover neither mass ratios below 5 nor a heavy species that is initially hot.

In a rate equation of the Landau--Spitzer form, both species remain Maxwellian, and the collisions enter only through a Coulomb logarithm that depends on the instantaneous temperatures. In the extensions cited above, this logarithm contains screening, that is, the weakening of the interaction between distant particles by the rearrangement of the other charges, and correlations, that is, the departure of the positions of the particles from a random arrangement, which carries potential energy. Such an equation does not follow how the velocity distributions and the correlations themselves evolve. We examine three consequences. First, the velocity distributions, even if Maxwellian initially, are deformed during the relaxation. The Coulomb cross section decreases steeply with the relative speed of a pair, so that pairs of low relative speed exchange energy fastest. The slow particles of the hotter species therefore cool first, which leaves that species with an excess of fast particles relative to a Maxwellian of the same temperature; these exchange energy less efficiently, and the relaxation is slower than for Maxwellian species \cite{benedict12,rider95,bobylev97,bd17,guo26}. The effect is expected to be largest for comparable masses, because collisions within each species then restore the Maxwellians no faster than the species exchange energy \cite{benedict12}. Second, at strong coupling, kinetic energy is exchanged with the potential energy of the correlations, which makes the temperatures oscillate \cite{bd17,chen04,murillo06}. Third, when the masses differ, the relaxation time depends on which species is hot, that is, has the higher initial temperature. A rate equation contains part of this dependence, through the temperature of the relative motion of a pair, which is closer to the temperature of the lighter species. The correlations between the two species, however, are governed by this mass-weighted temperature as well \cite{seuferling89,shaffer17} and must adjust to it after the start; the rate equation does not follow this adjustment. We return to these effects in Secs.~IV and V.

Here we report MD simulations of two ion species of equal charge and number density, interacting through the bare Coulomb potential in a uniform neutralizing background. We consider mass ratios of 1, 2, 4, and 16 at coupling strengths $\Gamma = 0.1$, 0.5, and 2.5. For each pair of unequal masses, we simulate both orderings of the initial temperatures, at an initial temperature ratio of 2. The positions are sampled from equilibrium at the mean temperature, and each species is given Maxwellian velocities at its own initial temperature; this is the initial state assumed by kinetic models. Each relaxation curve is characterized by its time integral, which includes the initial stage. We compare the simulations with the effective potential theory (EPT) \cite{bd13,bd14}, which computes the Coulomb logarithm from the equilibrium pair structure of the plasma and which we take as a representative of rate equations with Maxwellian species. We ask how well it predicts the relaxation time and the change of the relaxation time when the initial temperatures are interchanged.

At $\Gamma = 0.1$, where a description by binary collisions is valid, we also compare two Boltzmann calculations with the same cutoff of the impact parameter. The cutoff is fixed independently, by an MD measurement of the friction between two species of equal mass, that is, of the rate at which collisions remove a relative drift given to the two species. One calculation constrains both species to remain Maxwellian, and the other lets their velocity distributions evolve. The difference between the two isolates the effect of the deformation within the model. The difference that remains between the second calculation and MD is compared with an estimate of dynamic screening, the dependence of the screening of a particle on its speed.

The paper is organized as follows. Section~II describes the system, the simulations, and the quantities used to characterize the relaxation, and Sec.~III the theory and the kinetic calculations compared with them. Section~IV presents the results, and Sec.~V discusses the two effects that determine the relaxation time at weak coupling and what changes at strong coupling. Section~\ref{sec:use} gives a self-contained procedure for obtaining relaxation times in physical units, with a table and a worked example; it is intended for practical applications and can be read without the rest of the paper. Section~VII summarizes the conclusions, and the appendices give simulation details and derivations.

\section{System and simulation method}

\subsection{System and units}
We consider two species of classical point charges, $a$ and $b$, with the same charge $q$ and masses $m_a$ and $m_b$. We label the initially hotter species $a$ and refer to it as the hot species. The number densities are equal, $n_a = n_b = n/2$, where $n$ is the total number density. The particles move in a uniform, rigid neutralizing background. Without it, the periodic cell would carry a net charge, for which the electrostatic energy of the periodic system is not defined. The background neutralizes the total charge but does not rearrange around the ions, so that there is no screening by electrons; this corresponds to electrons hot enough not to respond to the ions (Sec.~VI\,a). All particles interact through the bare Coulomb potential $q^2/r$ (Gaussian units are used throughout); screening is not built into the interaction but arises from the rearrangement of the ions themselves.

Lengths are measured in units of $r_0 = n^{-1/3}$; the Wigner--Seitz (ion-sphere) radius is $r_{\rm WS} = (3/4\pi n)^{1/3} = 0.620\,r_0$. Temperatures are measured in energy units and scaled by $T_0$, the initial temperature of the hot species, and masses by $m_0$, the mass of the lighter species. The unit of time is $t_0 = r_0/\sqrt{2T_0/m_0}$. The coupling strength is
\begin{equation}
\Gamma = \frac{q^2}{r_0 T_0},
\end{equation}
which is related to the ion-sphere definition $\Gamma_{\rm WS} = q^2/(r_{\rm WS}T)$ by $\Gamma_{\rm WS} = 1.612\,\Gamma\,T_0/T$. The plasma frequency of the mixture is $\omega_p^2 = \sum_s 4\pi n_s q^2/m_s$, that is, $\omega_p^2 t_0^2 = \pi\Gamma\,(m_0/m_a + m_0/m_b)$, and $t_p = 2\pi/\omega_p$ is the plasma period. We use $\mu = m_{\rm heavy}/m_{\rm light} \ge 1$ for the mass ratio and write $m_{\rm hot}{:}m_{\rm cold}$ to indicate in addition which species is initially hot: $1{:}4$ means that the light species is initially hot and $4{:}1$ that the heavy species is, and both have $\mu = 4$.

The species temperature is defined from the kinetic energy, $T_s = m_s\langle w_s^2\rangle_s/3$, where $\langle\dots\rangle_s$ is the average over the particles of species $s$ and $\mathbf w_s = \mathbf v - \mathbf V_s$ is the velocity relative to the species mean $\mathbf V_s$. The quantity we follow is the normalized temperature difference
\begin{equation}
\dTh(t) = \frac{T_a(t) - T_b(t)}{T_a(0) - T_b(0)} ,
\end{equation}
which starts at unity and decays to zero.

\subsection{Molecular dynamics}
The simulations were performed with CCMD \cite{ccmd}, a molecular dynamics code for Coulomb systems that runs on graphics processing units. We developed CCMD as the successor to the code of Ref.~\cite{jo25}. We use $N = 81\,920$ particles in a cubic box of side $L = 43.43\,r_0$ with periodic boundary conditions. Forces are computed with a periodic fast multipole method; the relative root-mean-square force error against Ewald summation is below $10^{-6}$. The pair force is capped at its value at $r_{\min} = 0.01\,r_0$, a distance that a pair reaches only if its relative kinetic energy is of order $100\,\Gamma\,T_0$. The equations of motion are integrated with the velocity Verlet algorithm with $\Delta t = 0.002\,t_0$, and the total energy is conserved to better than $10^{-6}$ (relative). With four times as many particles, for equal masses, the relaxation time $\tint$ defined in Sec.~II\,D changed by 1.4\% or less, which is within two standard errors. Code versions, force-calculation parameters, and these tests are given in Appendix~A.

\subsection{Initial states}
The initial state is constructed so that positions and velocities are statistically independent and each species has a Maxwellian velocity distribution, as assumed by the theory compared here. Earlier simulations used separate thermostats \cite{glosli08,shaffer17} or rescaled the velocities of an equilibrium state \cite{lavrinenko24}. Our preparation is of the latter type. It produces a fast initial stage of the relaxation, which Ref.~\cite{lavrinenko24} excluded from the analysis and which we include in the measurement.

To obtain the initial positions, a one-temperature system is equilibrated at the mean temperature $\bar T = [T_a(0) + T_b(0)]/2$ and the given $\Gamma$; since the equilibrium distribution of positions does not depend on the masses, the same configurations serve all mass ratios. For each simulation, one stored configuration is taken, and the particles are assigned to the two species at random. New velocities are drawn for each species from a Maxwellian at $T_a(0)$ or $T_b(0)$ and corrected for finite-sample fluctuations, by a shift and a linear transformation, so that each species has zero mean velocity, an isotropic covariance, and exactly the prescribed temperature. The system is then released, that is, evolved at constant energy without a thermostat.

Two equilibration protocols were used (Appendix~A): (i) repeated rescaling of the velocities to $\bar T$, and (ii) a Langevin thermostat followed by a stage at constant energy. Protocol (i) leaves long-wavelength plasma oscillations excited above their thermal level; the thermostat of protocol (ii) damps them. At $\Gamma = 0.5$, the excess energy left by protocol (i) shifted the relaxation times for unequal masses by 5 to 6\%, in opposite directions for the two orderings of the initial temperatures. All results at $\Gamma = 0.5$, and those with unequal masses at $\Gamma = 0.1$, are therefore from protocol (ii). Appendix~A gives the shifts at each coupling and discusses the effect on the remaining data.

Because the velocities are drawn independently of the positions, each particle is as likely to move along the force on it as against it, so that the mean rate of energy exchange between the species vanishes at $t = 0$, and $\dTh$ departs from unity quadratically in time. For the present preparation the leading term follows without approximation (Appendix~B): $\dTh = 1 - (\omega_p t)^2/3 + \dots$ for all mass ratios, independent of the coupling strength and of the temperature difference. The same calculation gives the initial exchange between kinetic and potential energy, which vanishes for equal masses and whose direction depends on which species is hot.

At each coupling strength, $\Gamma = 0.1$, 0.5, and 2.5 ($\Gamma_{\rm WS} = 0.21$, 1.07, and 5.4 at the mean temperature), we study seven conditions with $(T_a, T_b) = (1, 0.5)\,T_0$: $m_{\rm hot}{:}m_{\rm cold} = 16{:}1$, $4{:}1$, $2{:}1$, $1{:}1$, $1{:}2$, $1{:}4$, and $1{:}16$. Each condition is simulated with 10 to 20 independent initial states (Table~I). Each run lasts, after release, at least 4.8 relaxation times predicted by EPT (Sec.~III\,B), five or more in most cases, and at least 20 plasma periods. Supplementary simulations, used for convergence tests and for other temperature ratios, are summarized in Appendix~A.

\subsection{Measure of the relaxation}
We characterize each relaxation curve by its integral relaxation time
\begin{equation}
\tint = \int_0^\infty \dTh\,dt ,
\label{eq:tint}
\end{equation}
defined identically for the simulations and for the theory. It is the area under the normalized curve. For a single exponential it equals the decay time; for a curve of any other shape, it includes both the initial stage and the late part of the relaxation, such as the oscillations found at strong coupling (Sec.~IV\,A). Unlike a fitted decay time, it depends on a fitting interval only through a small correction for the tail of the integral (below).

To describe the shape of a curve, and to complete the integral beyond the end of the direct integration, we also fit an exponential to it between $\dTh = 0.74$ and 0.08 ($-0.3 \ge \ln\dTh \ge -2.5$). The range is fixed in $\dTh$, not in time, and is the same for all conditions and for the theory. Its time constant $\tfit$ is the decay time of the later stage of the relaxation, and the value of $\ln\dTh$ at $t = 0$ on the fitted line, which we call the slip, shows how far the early relaxation departs from that exponential: the slip is zero for a pure exponential, negative when the curve initially decays faster than that exponential, and positive when it initially decays more slowly. Besides supplying the tail of the integral, these two numbers are used only to describe the two-stage relaxation at strong coupling (Sec.~IV\,A). They are listed in Appendix~A together with their sensitivity to the fitting range.

The curves of all initial states of a condition are averaged before the analysis. Equation~(\ref{eq:tint}) is the definition; in practice, the averaged curve is integrated directly up to a time $t_c = \max(5\,\tint, 8\,t_p)$, and the remainder is added as the integral of the fitted exponential beyond $t_c$. Since $t_c$ contains $\tint$, the two are updated in turn until $\tint$ no longer changes. The first limit suffices where the relaxation is close to exponential. The second is needed at strong coupling, where a small part of the temperature difference persists over several plasma periods (Sec.~IV\,A). Every run is longer than $t_c$, and the tail contributes 2.4\% of $\tint$ or less, so that the fit hardly affects it. The same rule is applied to all conditions and to the theory. Changing either limit or the estimate of the tail changes $\tint$ by 2\% or less (Appendix~A). We use $\tint$ for all comparisons with theory; only for mass ratio 16 at $\Gamma = 2.5$ do we also compare the fitted decay time of the slow stage with EPT (Sec.~IV\,B). The integration limit of the Boltzmann calculation is given in Appendix~C.

We estimate the statistical error in two ways and quote the larger: by repeating the analysis on random resamplings of the initial states (bootstrap), and from the scatter of the values obtained from single initial states, divided by $\sqrt{N_{\rm init}}$, where $N_{\rm init}$ is the number of initial states.

To compare different masses and temperatures on one scale, we divide the Landau--Spitzer relaxation time for a unit Coulomb logarithm, $\tau_1$, by the measured time:
\begin{equation}
\Leff = \frac{\tau_1}{\tint},
\label{eq:leff}
\end{equation}
where
\begin{equation}
\frac{\tau_1}{t_0} = \frac{3\,m_a m_b\,S^{3/2}}{8\sqrt{\pi}\,\Gamma^2}, \qquad S = \frac{T_a}{m_a} + \frac{T_b}{m_b},
\label{eq:tau1}
\end{equation}
evaluated at the initial temperatures, with masses in units of $m_0$ and temperatures in units of $T_0$. In the Landau--Spitzer theory the relaxation time is $\tau_1/\ln\Lambda$, where the Coulomb logarithm $\ln\Lambda$ results from cutting off the collision integral at the Debye length and at the distance of closest approach. $\Leff$ is thus the Coulomb logarithm that the Landau--Spitzer formula would need to reproduce the measured time, and comparing it with the logarithm of a theory tests that theory. $\Leff$ is large at weak coupling, where many distant, weak collisions dominate, and decreases with increasing coupling. When it is near or below unity, the picture of many small-angle binary collisions no longer applies, and $\Leff$ is simply the relaxation rate in units of $1/\tau_1$.

\subsection{Velocity moments}
The departure of each velocity distribution from a Maxwellian is followed through the moments defined by Ji and Held \cite{ji06,ji08}. Since the density, the mean velocity, and the temperature of each species are fixed by the definitions above, the lowest-order moment that measures the shape of the distribution is a fourth-order one,
\begin{equation}
\mm_s = \sqrt{\tfrac{8}{15}}\left\langle \tfrac{15}{8} - \tfrac{5}{2}c_s^2 + \tfrac12 c_s^4\right\rangle_s ,
\end{equation}
where $\mathbf c_s = \mathbf w_s/v_{Ts}$ and $v_{Ts} = (2T_s/m_s)^{1/2}$ is evaluated with the instantaneous species temperature. The moment $\mm_s$ vanishes for a Maxwellian. For the distributions studied here, positive values indicate an excess of fast particles relative to a Maxwellian of the same temperature and negative values a deficit; $\mm_s$ equals $\sqrt{15/8}\,\kappa_s/3$, where $\kappa_s$ is the excess kurtosis of one velocity component. The same moment framework is used for flow and heat flux in Refs.~\cite{ji06,ji08,jo25,jo24thesis}. The statistical noise of $\mm_s$ for one initial state is $0.005$.

\section{Theory and kinetic calculations}
We compare the simulations with two kinds of calculation. The first is a rate equation in which both species stay Maxwellian and all collision physics is contained in one Coulomb logarithm; this is the form in which temperature relaxation enters fluid and transport codes. As its representative we take the effective potential theory (EPT) of Baalrud and Daligault \cite{bd13,bd14}, which computes the logarithm without adjustable parameters from the equilibrium structure of the plasma and applies from weak to strong coupling. We also perform kinetic calculations in which the velocity distributions are free to depart from Maxwellian form. They show what the rate equation misses at weak coupling, where the description by binary collisions is valid.

\subsection{Rate equation}
The rate equation for the temperature difference $\Delta T = T_a - T_b$ is
\begin{subequations}\label{eq:rate}
\begin{gather}
\frac{d\Delta T}{dt} = -\frac{\Delta T}{\tau}, \label{eq:rate-a}\\
\tau = \frac{\tau_1}{L}, \label{eq:rate-b}
\end{gather}
\end{subequations}
Here $\tau_1$ is Eq.~(\ref{eq:tau1}) evaluated at the instantaneous temperatures, whereas the normalization in Eq.~(\ref{eq:leff}) uses its value at $t = 0$. For equal densities, Eq.~(\ref{eq:rate}) follows from the energy moment of a binary-collision operator when both species are Maxwellian; with $L = \ln\Lambda$ it is the Landau--Spitzer result. A theory of this kind is specified by its logarithm $L$. All such theories use two quantities: the temperature of the relative motion of an $a$--$b$ pair, that is, of the distribution of the relative velocities $\mathbf u = \mathbf v_a - \mathbf v_b$,
\begin{equation}
T_{ab} = \frac{m_{ab}\langle u^2\rangle}{3} = \frac{m_b T_a + m_a T_b}{m_a + m_b},
\end{equation}
where $m_{ab} = m_am_b/(m_a + m_b)$ is the reduced mass, and the thermal distance of closest approach $b_C = q^2/T_{ab}$, at which the Coulomb energy of a pair equals $T_{ab}$. At lower relative speeds, individual pairs have a larger distance of closest approach and a smaller logarithm; a lower $T_{ab}$ therefore gives a smaller thermally averaged logarithm.

\subsection{Effective potential theory}
In EPT \cite{bd13,bd14}, a colliding pair interacts not through the bare Coulomb potential but through a potential that includes the average effect of the surrounding particles, the potential of mean force $\phi(r) = -T\ln g(r)$. Here $g(r)$ is the equilibrium pair distribution function, the probability of finding another particle at distance $r$ relative to that in an uncorrelated system. $L_{\rm EPT}$ is then computed in the same way as the Coulomb logarithm: from the momentum-transfer cross section, which measures how strongly collisions deflect the colliding pairs, with $\phi(r)$ in place of the Coulomb potential, averaged over the thermal speeds of the pairs and normalized so that it reduces to the Coulomb logarithm at weak coupling. We obtain $g(r)$ from the hypernetted-chain equation for the one-component plasma at the coupling $q^2/(r_{\rm WS} T_{ab})$; for equal charges, the pair structure of the mixture is that of the one-component plasma at the same total density. The theory contains no adjustable length. Two choices enter our evaluation. First, $g(r)$ is defined for a plasma in equilibrium at one temperature, so that with two temperatures one must choose the temperature at which it is computed; we use $T_{ab}$, and we also evaluate the theory with the structure at the mean temperature $\bar T$, at which the initial positions are equilibrated. Second, we use the momentum-transfer integral alone, without the modified-Enskog factor that Ref.~\cite{bd15} introduced for the self-diffusion and viscosity of the one-component plasma. The effect of both choices is stated where it matters (Secs.~IV\,B and IV\,C).

\subsection{Evaluation}
For each condition, we solve Eq.~(\ref{eq:rate-a}) with $\tau$ from Eq.~(\ref{eq:rate-b}) and $L = L_{\rm EPT}$, using $T_a + T_b = {\rm const}$ to obtain the two temperatures, so that $L$ is updated with the instantaneous temperatures. Because $L$ then changes during the relaxation, the theoretical curves are not exactly exponential either; we therefore analyze them in the same way as the simulations (Sec.~II\,D), which removes the bias of comparing a time-dependent rate with a single-exponential fit \cite{dd08}. In the rate equation, each collision is complete and isolated, so that the total kinetic energy is conserved. At strong coupling, the potential energy stored in the correlations changes during the relaxation (Sec.~IV\,A); this exchange between kinetic and potential energy is absent from the theory.

\subsection{Kinetic calculations with non-Maxwellian distributions}
The rate equation assumes that both species remain Maxwellian. To see how much this assumption matters, we also solve two kinetic equations in which the velocity distributions of both species are free to deform, including collisions within each species: (i) the isotropic two-species Landau Fokker--Planck equation with a constant Coulomb logarithm, and (ii) the Boltzmann equation for binary Rutherford collisions with a fixed maximum impact parameter $b_{\max}$, solved by a particle Monte Carlo method (Appendix~C). We call (ii) the binary Boltzmann calculation.

The kinetic calculations need the strength of the collisions as an input. In the binary Boltzmann calculation, this input is the cutoff $b_{\max}$. It is not fitted to the present simulations, and it is not taken from a theory. We measure it in a simpler process, with the same MD code and the same short-range softening (Appendix~C): two labeled species of equal mass are given a relative drift, and the rate at which collisions remove the drift, the friction, gives the logarithm of momentum exchange $L_{\rm fr} = 1.89 \pm 0.10$. The relaxation simulations themselves have no mean flow; the friction serves only to calibrate the strength of the collisions. We choose $b_{\max}$ so that the thermally averaged logarithm at $\bar T$ equals $L_{\rm fr}$, which gives $b_{\max} = 0.69\,r_0$ at $\Gamma = 0.1$, and we use this cutoff for every mass ratio. $L_{\rm fr}$ absorbs every effect on the friction in the simulation, including dynamic screening, so that the calculation reproduces the measured rate of momentum exchange for equal masses. In the Landau--Spitzer description, momentum and energy are exchanged with the same logarithm. A difference between the simulated relaxation and this calculation, which already contains the deformation, therefore indicates that the two rates are not governed by the same logarithm (Sec.~V\,a). What the calculation lacks is the part of dynamic screening that acts differently on the exchange of energy and of momentum; we estimate this part separately (Appendix~D).

As a reference for the effect of the deformation, we repeat the binary Boltzmann calculation with the same cutoff but with both species constrained to remain Maxwellian. We call this the Maxwellian baseline; it is a rate equation for Maxwellian species whose logarithm is fixed by the simulated friction. We apply none of these calculations at $\Gamma \ge 0.5$, where $\Leff$ from the simulations is below unity and a description by many small-angle binary collisions is not valid.

\section{Results}
We first describe the shape of the relaxation curves, which decides how the two relaxation times are to be read (Sec.~IV\,A). We then compare the relaxation times with EPT and with the kinetic calculations, first as a function of the mass ratio (Sec.~IV\,B) and then as a function of which species is hot (Sec.~IV\,C). Finally, we examine the deformation of the velocity distributions on which the kinetic calculations rest (Sec.~IV\,D).

\begin{table}[tb]
\caption{Integral relaxation times for $(T_a, T_b) = (1, 0.5)\,T_0$, in units of $t_0$. $N_{\rm init}$ is the number of initial states and $t_p$ the plasma period. EPT is analyzed as the simulations (Sec.~III\,C); the last column is the ratio of the simulated to the EPT time. Numbers in parentheses are statistical errors in the last digits.}
\label{tab:tau}
\begin{ruledtabular}
\begin{tabular}{ccrrlrc}
$\Gamma$ & $m_{\rm hot}{:}m_{\rm cold}$ & $N_{\rm init}$ & $t_p$ & $\tint$ & EPT & MD/EPT\\
\hline
0.1 & $16{:}1$ & 10 & 10.88 & 116.3(11) & 128.1 & 0.91 \\
0.1 & $4{:}1$ & 10 & 10.03 & 37.88(25) & 42.6 & 0.89 \\
0.1 & $2{:}1$ & 10 & 9.15 & 24.27(21) & 29.1 & 0.83 \\
0.1 & $1{:}1$ & 18 & 7.93 & 19.64(9) & 23.5 & 0.84 \\
0.1 & $1{:}2$ & 10 & 9.15 & 29.54(18) & 31.8 & 0.93 \\
0.1 & $1{:}4$ & 10 & 10.03 & 47.75(38) & 50.1 & 0.95 \\
0.1 & $1{:}16$ & 10 & 10.88 & 150.03(90) & 162.8 & 0.92 \\
\hline
0.5 & $16{:}1$ & 10 & 4.86 & 17.22(13) & 24.07 & 0.72 \\
0.5 & $4{:}1$ & 10 & 4.48 & 5.141(45) & 7.81 & 0.66 \\
0.5 & $2{:}1$ & 10 & 4.09 & 3.181(41) & 5.22 & 0.61 \\
0.5 & $1{:}1$ & 10 & 3.54 & 2.452(41) & 4.10 & 0.60 \\
0.5 & $1{:}2$ & 10 & 4.09 & 3.594(40) & 5.44 & 0.66 \\
0.5 & $1{:}4$ & 10 & 4.48 & 6.083(59) & 8.40 & 0.72 \\
0.5 & $1{:}16$ & 10 & 4.86 & 19.88(12) & 26.78 & 0.74 \\
\hline
2.5 & $16{:}1$ & 20 & 2.18 & 5.273(25) & 8.55 & 0.62 \\
2.5 & $4{:}1$ & 20 & 2.01 & 1.462(13) & 2.73 & 0.54 \\
2.5 & $2{:}1$ & 10 & 1.83 & 0.870(11) & 1.80 & 0.48 \\
2.5 & $1{:}1$ & 15 & 1.59 & 0.647(11) & 1.39 & 0.47 \\
2.5 & $1{:}2$ & 10 & 1.83 & 0.963(6) & 1.80 & 0.53 \\
2.5 & $1{:}4$ & 20 & 2.01 & 1.585(9) & 2.75 & 0.58 \\
2.5 & $1{:}16$ & 20 & 2.18 & 5.524(31) & 8.63 & 0.64 \\
\end{tabular}
\end{ruledtabular}
\end{table}

\subsection{Shape of the relaxation curves}
Before comparing relaxation times with theory, we ask whether a single exponential describes the relaxation. Figure~1 shows $\dTh(t)$ with the time scaled by $\tint$ of each condition, together with the local decay rate. At $\Gamma = 0.1$ and 0.5, the curves of all mass ratios lie close to the single exponential $e^{-t/\tint}$: an exponential fitted to their later part has a time constant within 13\% ($\Gamma = 0.1$) and 15\% ($\Gamma = 0.5$) of $\tint$ (Appendix~A). At these couplings, $\tint$ is thus also the decay time of an essentially exponential relaxation.

\begin{figure*}[tb]\centering
\includegraphics[width=\textwidth]{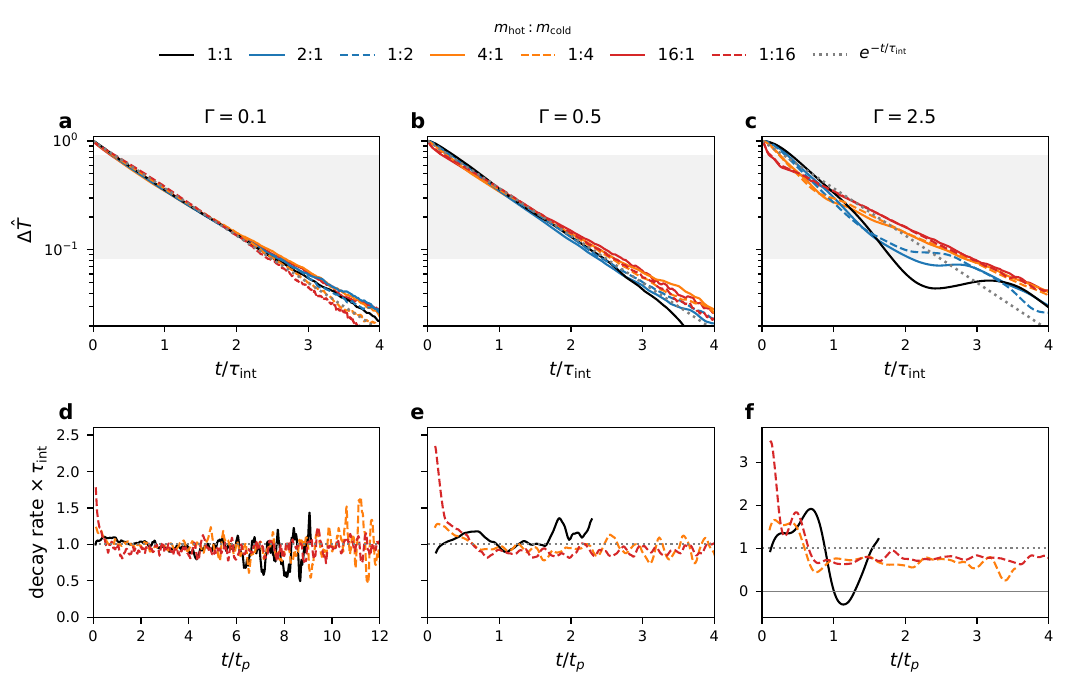}
\caption{(a)--(c) Normalized temperature difference against $t/\tint$ for $(T_a,T_b) = (1, 0.5)\,T_0$. Dashed lines, light species hot; solid lines, heavy species hot or equal masses; dotted line, $e^{-t/\tint}$; shaded band, fitting interval of $\tfit$. (d)--(f) Local decay rate $-d\ln\dTh/dt$ in units of $1/\tint$ against $t/t_p$, for $1{:}1$, $1{:}4$, and $1{:}16$, with the line styles of (a)--(c); the dotted horizontal line is the constant rate of the single exponential. The time axis extends to $12\,t_p$ at $\Gamma = 0.1$ and to $4\,t_p$ otherwise, and the vertical range of (f) is wider than that of (d) and (e).}
\end{figure*}

At $\Gamma = 2.5$, the relaxation proceeds in two stages (Fig.~1c). For mass ratios 4 and 16, the temperature difference drops rapidly during the first half plasma period and then decays more slowly. For mass ratio 16, the slower stage, extrapolated back to $t = 0$, starts from $\dTh = 0.72$ to 0.74 (slip $-0.33$ and $-0.30$), so that a quarter of the initial temperature difference relaxes in the fast initial stage. For equal masses, the order is reversed: the decay starts slowly, in accordance with the quadratic onset, and then accelerates. In addition, the decay rate varies periodically, with a period close to the plasma period: it is high up to about $0.75\,t_p$, falls to zero near $t_p$, is slightly negative between 1.0 and $1.3\,t_p$, where $\dTh$ rises from 0.044 to 0.052, and recovers (Fig.~1f).

This variation accompanies an oscillation of the structure within each species. Figure~2 shows the change of $(U_{aa} - U_{bb})/N$, where $U_{ss}$ is the total potential energy of the pairs within species $s$ and $N$ is the total number of particles. It rises by 0.036 to $0.047\,T_0$ at $0.25\,t_p$ for mass ratios up to 4, 10 to 13\% of the initial difference in kinetic energy, and then oscillates with a period of about $t_p$. The same variation is present in the data from the earlier code (Appendix~A) and for both equilibration protocols, so that it is not a feature of the preparation.

\begin{figure}[tb]\centering
\includegraphics[width=\columnwidth]{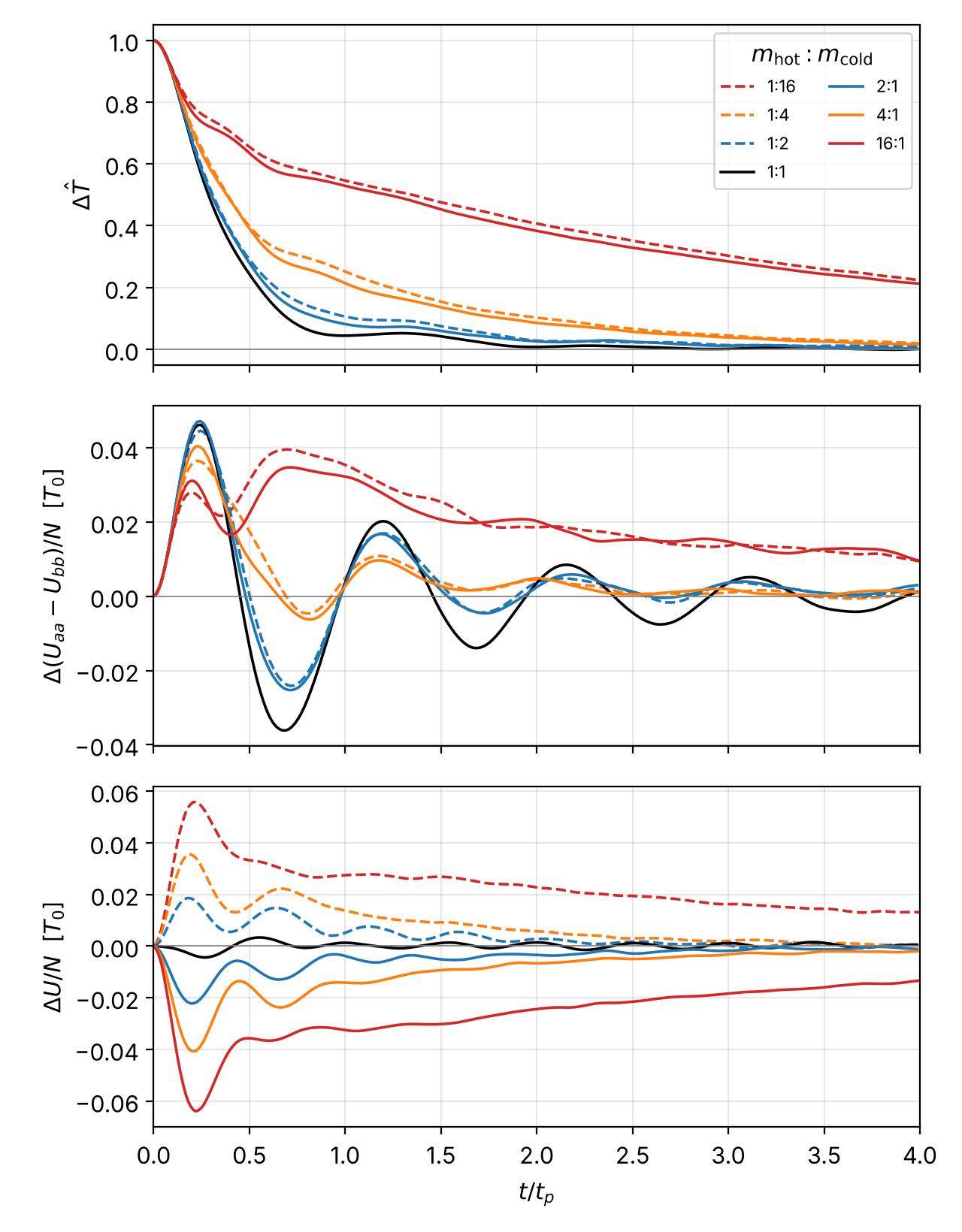}
\caption{Relaxation at $\Gamma = 2.5$ for $(T_a, T_b) = (1, 0.5)\,T_0$, against time in plasma periods $t_p$ of each mixture. Top: normalized temperature difference. Middle: change of $(U_{aa} - U_{bb})/N$, the difference between the total potential energies of the pairs within the hot and within the cold species, divided by the total number of particles. Bottom: change of the total potential energy per particle. Averages over 15 initial states (10 for mass ratio 2; for mass ratios 4 and 16, 15 of the 20 initial states of Table~I), without smoothing. Dashed lines, light species hot; solid lines, heavy species hot or equal masses. The initial decrease of $\dTh$ is the same for all mass ratios (Appendix~B).}
\end{figure}

Because of this variation, a decay time of the slow stage alone is well defined only when that stage extends over several plasma periods. This is the case for mass ratio 16 at $\Gamma = 2.5$ ($\tint = 2.4$ to $2.5\,t_p$), where $\tfit$ changes by 4\% or less when either end of the fitting range is moved (Appendix~A). For mass ratios 4 and below, $\tint$ is only 0.41 to $0.79\,t_p$, and $\tfit$ changes by 9 to 39\% with the fitting range, because the oscillation falls differently within it; we do not use $\tfit$ there. At these mass ratios the temperature difference also does not decay at a single rate after it has first fallen below 5\% of its initial value: for equal masses it stays near 0.05 for more than half a plasma period (Fig.~1c). The part of $\tint$ that accumulates after this point is 15\% for equal masses, 11 to 13\% at mass ratio 2, and 9\% at mass ratio 4, whereas it would be 5\% for a single exponential. For this reason the integral of Eq.~(\ref{eq:tint}) is extended to 8 plasma periods (Sec.~II\,D). At $\Gamma = 0.1$ and 0.5, the same changes of the range shift $\tfit$ by 9\% or less. The comparisons below therefore use $\tint$, which includes the fast initial stage. At $\Gamma = 2.5$ and mass ratio 16, we also use $\tfit$ to compare the decay time of the slow stage with theory; elsewhere it appears only for the data from the earlier code (Appendix~A), for which $\tint$ is not comparable.

\subsection{Dependence on the mass ratio}
Here we ask how well a rate equation with Maxwellian species and one logarithm, EPT, describes the relaxation time, and how the agreement changes with the mass ratio. Figure~3 compares $\Leff = \tau_1/\tint$ of the simulations with that of EPT over mass ratios $m_{\rm hot}{:}m_{\rm cold}$ from $1{:}16$ (light species hot) to $16{:}1$ (heavy species hot). In EPT, $\Leff$ decreases as the hot species becomes heavier. Light particles move faster than heavy ones at the same temperature, so that the relative speed of an $a$--$b$ pair, and hence $T_{ab}$, is set mainly by the temperature of the lighter species: $T_{ab}$ is $0.97\,T_0$ for $1{:}16$ but $0.53\,T_0$ for $16{:}1$ at $t = 0$. Slower pairs have a smaller logarithm.

\begin{figure*}[tb]\centering
\includegraphics[width=\textwidth]{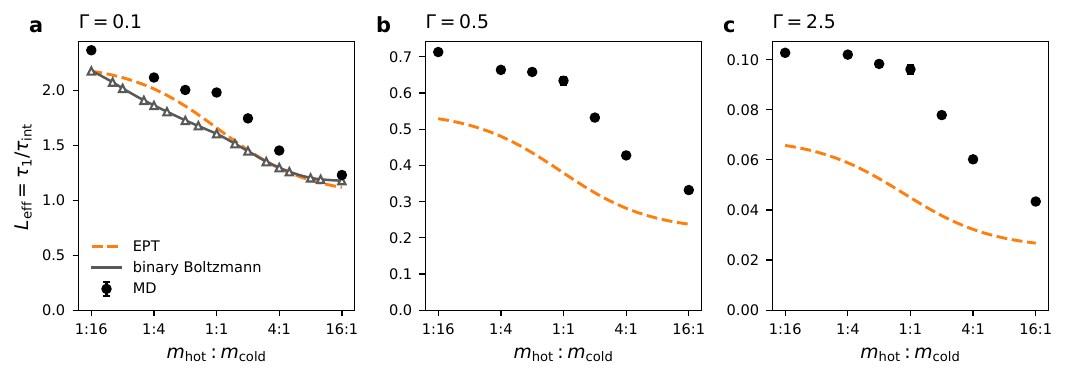}
\caption{Effective Coulomb logarithm $\Leff = \tau_1/\tint$ against $m_{\rm hot}{:}m_{\rm cold}$ for $(T_a,T_b) = (1, 0.5)\,T_0$. For a given condition, a larger $\Leff$ means a shorter relaxation time (Table~I gives the ratios of the times); the vertical scales of the panels differ. Points: simulations, with statistical errors (smaller than the symbols). Dashed curves: EPT, analyzed in the same way. Gray curve with triangles in (a): binary Boltzmann calculation of Sec.~III\,D (triangles: computed mass ratios; curve: monotone interpolation in the logarithm of the mass ratio).}
\end{figure*}

At $\Gamma = 0.1$, the simulations follow this dependence, and EPT agrees with them within 17\%: the ratio of the simulated to the EPT relaxation time is 0.83 to 0.95 (Table~I). At $\Gamma = 0.5$, the simulations relax faster than EPT, with ratios of 0.60 to 0.74. At $\Gamma = 2.5$, the simulated $\Leff$ from $\tint$ is nearly constant, 0.096 to 0.103, from $1{:}1$ to $1{:}16$, and decreases to 0.043 for $16{:}1$. The ratio of the simulated to the EPT relaxation time is 0.47 to 0.64 there, so that the simulated $\Leff$ lies above the EPT curve in Fig.~3(c). At mass ratio 16, where the slow stage can be fitted (Sec.~IV\,A), most of this difference comes from the fast initial stage: the decay time $\tfit$ of the slow stage is 0.83 to 0.84 of that of EPT analyzed in the same way. The slow stage alone is thus described by EPT within 17\%, whereas the fast initial stage, in which a quarter of the temperature difference relaxes, is not.

These ratios depend on the two choices of Sec.~III\,B to different degrees. With the structure at $\bar T$ instead of $T_{ab}$, they change by 3.3\% or less. The modified-Enskog factor has a larger effect. It has not been formulated for the exchange of energy between two species; if we multiply the EPT rate by the factor of Ref.~\cite{bd15}, evaluated with their prescription at the coupling $q^2/(r_{\rm WS}T_{ab})$, the rate increases by 7 to 15\% at $\Gamma = 0.1$, 33 to 40\% at $\Gamma = 0.5$, and 44\% at $\Gamma = 2.5$, and the ratios of simulated to EPT times become 0.92 to 1.03, 0.82 to 1.00, and 0.67 to 0.92. The absolute agreement at $\Gamma \ge 0.5$ therefore depends on this factor; at $\Gamma = 0.1$, the agreement is within 17\% in either case.

At every coupling, the simulations relax faster than EPT by the largest margin for equal masses and for mass ratio 2 with the heavy species hot: at $\Gamma = 0.1$, 0.5, and 2.5 the ratio is 0.84, 0.60, and 0.47 for equal masses and 0.83, 0.61, and 0.48 for $2{:}1$, against 0.91 to 0.92, 0.72 to 0.74, and 0.62 to 0.64 at mass ratio 16. The contrast between equal masses and mass ratio 16 grows with the coupling. It does not depend on the choices above, because the modified-Enskog factor varies by 8\% or less with the mass ratio: with the factor, the ratios are 0.92, 0.82, and 0.67 for equal masses, against 0.99 to 1.02, 0.99 to 1.00, and 0.89 to 0.92 at mass ratio 16. The largest differences from EPT thus occur at mass ratios 1 and 2, below the mass ratios of 5 and larger covered by the earlier simulations of this system, which had the light species hot \cite{dd08,lavrinenko24}. Section~V\,a examines the origin of the contrast at weak coupling.

The binary Boltzmann calculation, which lets the distributions deform, gives relaxation times at $\Gamma = 0.1$ that are longer than the simulated ones at every mass ratio (Fig.~3a). The ratio of calculated to simulated time decreases from $1.23(1)$ for equal masses to $1.09(1)$ and $1.04(1)$ at mass ratio 16 (light and heavy species hot); Table~\ref{tab:lb} lists all seven conditions. The errors are statistical, almost entirely from the simulations. The uncertainty of $L_{\rm fr}$ adds a common 5\%, and a cutoff that follows the instantaneous Debye length would raise these ratios by about 1\% (Appendix~C). This calculation takes the strength of the collisions from the exchange of momentum, the friction, and uses it for the exchange of energy. The simulations exchange energy faster than this predicts, by 23\% for equal masses but only 4 to 9\% for mass ratio 16. Section~V\,a compares this difference with an estimate of the effect of dynamic screening.

\begin{table*}[tb]
\caption{Corrections of the logarithms of friction and energy exchange by dynamic screening, for equal densities and charges (statistical error 0.002 to 0.003), and the simulated factors at $\Gamma = 0.1$. $\Delta L_V$, $\Delta L_T$, and the factor $F = 1 + [\Delta L_T(\mu)-\Delta L_V(1)]/L_{\rm fr}$ with $L_{\rm fr} = 1.89$ are for equal temperatures (Appendix~D). $F_2$ is the ratio of the integral relaxation time without the correction to that with it, along the relaxation from $(1, 0.5)\,T_0$, for the light and the heavy species hot; values above unity mean faster relaxation with the correction. $F$ and $F_2$ are the factors omitted by the binary Boltzmann calculation (Sec.~V). The last two columns give the ratio of the integral relaxation time of the binary Boltzmann calculation to that of the simulations (Sec.~IV\,B), with statistical errors in the last digit; no simulations were made at mass ratio 8.}
\label{tab:lb}
\begin{ruledtabular}
\begin{tabular}{cccccccc}
$\mu$ & $\Delta L_V$ & $\Delta L_T$ & $F$ & $F_2$ (light hot) & $F_2$ (heavy hot) & Calc./MD (light hot) & Calc./MD (heavy hot)\\
\hline
1 & $-0.301$ & $+0.139$ & 1.233 & 1.228 & 1.228 & 1.23(1) & 1.23(1)\\
2 & $-0.310$ & $+0.081$ & 1.202 & 1.192 & 1.210 & 1.16(1) & 1.20(1)\\
4 & $-0.327$ & $-0.014$ & 1.152 & 1.152 & 1.151 & 1.14(1) & 1.12(1)\\
8 & $-0.340$ & $-0.084$ & 1.115 & 1.127 & 1.099 & --- & ---\\
16 & $-0.347$ & $-0.125$ & 1.093 & 1.114 & 1.065 & 1.09(1) & 1.04(1)\\
\end{tabular}
\end{ruledtabular}
\end{table*}

\subsection{Dependence on which species is hot}
For a given pair of masses, the relaxation is slower when the light species is the hot one. We measure this asymmetry by the direction ratio $R = \tint(\text{light hot})/\tint(\text{heavy hot})$, which equals unity for equal masses and, for any masses, in the limit of a small temperature difference. Reversing the ordering of the temperatures changes both $\tau_1$ and $\Leff$, so that Fig.~3 does not show directly which ordering relaxes more slowly; $R$ compares the relaxation times themselves, for the same two masses and the same two initial temperatures. When the light species is hot, the Landau--Spitzer time $\tau_1$ is longer, by factors 1.40, 1.84, and 2.48 at mass ratios 2, 4, and 16. At the same time the pairs move faster, so that the Coulomb logarithm is larger and the relaxation faster. The two effects partly counteract, so that $R$ stays close to unity: in the simulations it is 1.05 to 1.29. A small change in how the logarithm depends on temperature therefore changes $R - 1$ considerably, which makes $R$ a sensitive test of that dependence.

\begin{figure*}[tb]\centering
\includegraphics[width=\textwidth]{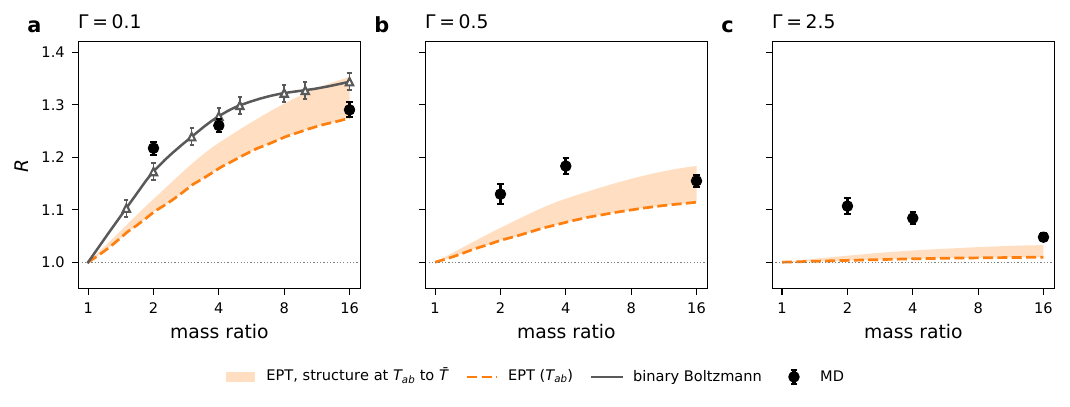}
\caption{Direction ratio $R = \tint(\text{light hot})/\tint(\text{heavy hot})$ against the mass ratio $\mu$ for $(T_a,T_b) = (1, 0.5)\,T_0$; $R > 1$ means that the relaxation is slower when the light species is hot. Points: simulations, with statistical errors. Dashed curves: EPT with the structure at $T_{ab}$, analyzed in the same way; the band spans the range between this evaluation and EPT with the structure at $\bar T$ and is not an error band. In (a): binary Boltzmann calculation (gray curve; triangles are the computed mass ratios, with error bars that include a systematic error of 0.016, and the curve is a monotone interpolation in the logarithm of the mass ratio).}
\end{figure*}

Figure~4 shows $R$. EPT gives a ratio that increases slowly and monotonically with the mass ratio: 1.04, 1.08, and 1.11 at mass ratios 2, 4, and 16 for $\Gamma = 0.5$, and 1.00 to 1.01 at $\Gamma = 2.5$. This ratio is sensitive to the temperature of the structure: with the structure at $\bar T$, EPT gives 1.07, 1.12, and 1.18 at $\Gamma = 0.5$ and 1.01 to 1.03 at $\Gamma = 2.5$ (band in Fig.~4); the modified-Enskog factor changes $R$ by 0.03 or less at these couplings. The simulations do not follow the trend of either evaluation. At $\Gamma = 0.5$, $R = 1.130(19)$, $1.183(16)$, and $1.155(11)$ at mass ratios 2, 4, and 16, and at $\Gamma = 2.5$, $R = 1.107(15)$, $1.084(12)$, and $1.048(8)$. At mass ratios 2 and 4, the simulated asymmetry exceeds that of EPT for either structure temperature, by 0.06 to 0.11. At mass ratio 16, it lies between the two evaluations at $\Gamma = 0.5$ and 0.02 to 0.04 above them at $\Gamma = 2.5$. The excess over EPT is thus established at small mass ratios, and the simulated $R$ decreases from mass ratio 4 to 16 where EPT increases.

At $\Gamma = 0.1$, $R = 1.217(13)$, $1.260(13)$, and $1.290(14)$ at mass ratios 2, 4, and 16. At mass ratios 2 and 4, this is above EPT for either structure temperature (1.09 and 1.18 with the structure at $T_{ab}$; 1.12 and 1.23 at $\bar T$); at mass ratio 16, it lies between the two (1.27 and 1.35). The binary Boltzmann calculation gives $R = 1.173(2)$, $1.278(2)$, and $1.344(2)$ at these mass ratios, with systematic errors of up to 0.016 (Appendix~C). It is closer to the simulations than EPT at mass ratios 2 and 4, but the simulated ratio varies less with the mass ratio than the calculated one: it is higher by 0.044 at mass ratio 2 and lower by 0.054 at mass ratio 16. These differences are 3.5 and 3.7 times the statistical errors, and 2.2 and 2.5 times the errors when the systematic error of the calculation, which is included in the error bars of Fig.~4(a), is added in quadrature. The two agree at mass ratio 4 (1.4 statistical standard errors).

The origin of the excess of the simulated asymmetry over EPT at small mass ratios, which is present at all three coupling strengths, is open. At $\Gamma = 0.1$, a kinetic calculation in which the distributions deform accounts for part of it but differs from the simulated $R$ by more than two standard errors at mass ratios 2 and 16; a quantitative account is left for future work.

\subsection{Departure from Maxwellian distributions}
The kinetic calculations of Sec.~IV\,B rest on the deformation of the velocity distributions. Here we check whether the simulations show this deformation. The distributions start as Maxwellians, so that the deformation is produced by the relaxation itself. Figure~5 shows $\mm$ of the light species at $\Gamma = 0.1$.

\begin{figure}[tb]\centering
\includegraphics[width=\columnwidth]{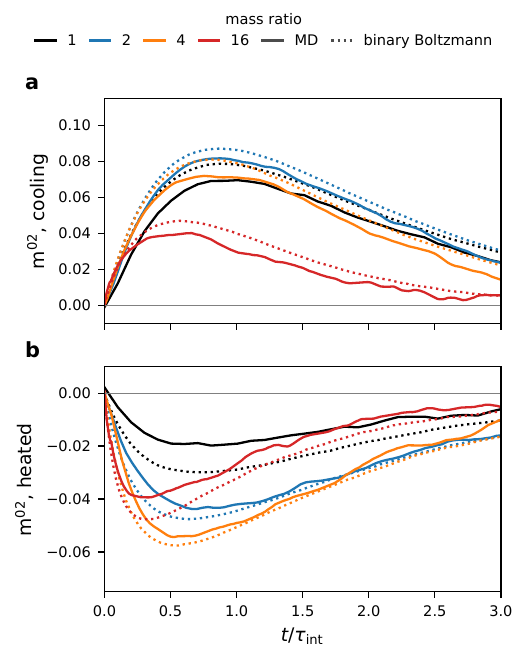}
\caption{Moment $\mm$ of the light species at $\Gamma = 0.1$ against $t/\tint$ for $(T_a, T_b) = (1, 0.5)\,T_0$; positive values mean an excess of fast particles relative to a Maxwellian. Time is in units of $\tint$ of each curve, simulated or calculated. (a) The light species is initially hot and cools ($m_{\rm hot}{:}m_{\rm cold} = 1{:}1$, $1{:}2$, $1{:}4$, and $1{:}16$). (b) The light species is initially cold and is heated ($1{:}1$, $2{:}1$, $4{:}1$, and $16{:}1$). For equal masses, the two panels show the hot and the cold species. Solid lines: simulations. Dotted lines: binary Boltzmann calculation.}
\end{figure}

When the light species cools, it develops an excess of fast particles ($\mm > 0$), and when it is heated, a deficit, with the extremum at 0.5 to $1.0\,\tint$ (at $0.35\,\tint$ for the heated light species at $16{:}1$), as in the binary Boltzmann calculation. For unequal masses, the simulated extremum is 0.83 to 0.95 of the calculated one, with statistical errors of 0.02 to 0.04. For equal masses, it is $0.88(2)$ of the calculated one for the cooling species, and the heated species reaches $-0.020$, against $-0.030$ in the calculation. The deformation in the simulations thus has the sign and the time dependence of the calculated one and a smaller amplitude. In the Landau Fokker--Planck calculation, which corresponds to the limit of a large logarithm, the amplitude is larger: the binary Boltzmann calculation gives 0.70 to 0.79 of it.

\section{Discussion}
\paragraph{Two effects at weak coupling.} At $\Gamma = 0.1$, the kinetic calculations separate two effects on the relaxation time, one lengthening it and the other shortening it. The two Boltzmann calculations of Sec.~III\,D, with and without the constraint to Maxwellian species and with the same cutoff, isolate the effect of the deformation within the model. The difference that remains between the unconstrained calculation and the simulations is then compared with an independent estimate of dynamic screening.

The first effect lengthens the relaxation. Collisions between the species act most strongly on pairs of low relative speed, so that the slow particles of the cooling species cool first and leave an excess of fast particles; the heated species is deformed in the opposite sense. Collisions within each species restore the Maxwellians only at a rate comparable to that of the exchange, so that the exchange of energy is slower than for Maxwellians at the same temperatures. In the binary Boltzmann calculation, this lengthens $\tint$ by factors 1.18 for equal masses, 1.16 to 1.21 at mass ratios 2 and 4, and 1.11 to 1.12 at mass ratio 16. The factor decreases with the mass ratio because collisions within each species become fast compared with the exchange.

The second effect shortens the relaxation. The simulated $\tint$ is shorter than the calculated one by factors of 1.04 to 1.23 (Sec.~IV\,B and Table~\ref{tab:lb}). Because the calculation takes the strength of the collisions from the friction for equal masses, these factors measure how much faster energy is exchanged than the friction implies.

We compare these factors with an estimate of the effect of dynamic screening. In the Lenard--Balescu description, dynamic screening changes the logarithm of the energy exchange by $\Delta L_T(\mu)$ and that of the friction by $\Delta L_V(\mu)$, where $\mu$ is the mass ratio (Appendix~D). For the energy exchange, this correction was calculated by Brown, Preston, and Singleton \cite{bps05}, including the constant that accompanies the logarithm, and by Brown and Singleton \cite{bs09} for mass ratios of the light to the heavy species up to 0.1; they found it to be below the 5\% statistical error of the simulations then available \cite{dd08} and noted that simulations with a smaller error could resolve it. For mass ratios 1 to 16, where the correction is larger, the present simulations resolve a difference between the simulated relaxation time and the friction-calibrated calculation; we test whether the estimated correction accounts for its size and for its dependence on the mass ratio. We calibrated the cutoff of the binary Boltzmann calculation with the friction measured for equal masses. The calculation therefore omits the difference between the energy-exchange correction at mass ratio $\mu$ and the friction correction at equal masses, that is, the factor $F = 1 + [\Delta L_T(\mu) - \Delta L_V(1)]/L_{\rm fr}$, evaluated to first order at equal temperatures. Table~\ref{tab:lb} gives $F$ together with $F_2$, the corresponding ratio of integral relaxation times for the initial temperatures of the simulations, which includes the change of the Debye length during the relaxation, and with the simulated factors. $F_2$ is 1.23 for equal masses and decreases to 1.11 and 1.07 at mass ratio 16 (light and heavy species hot). The estimate has the size of the simulated factors and the same trend with the mass ratio; the simulated factors lie within 3\% of $F_2$, below it in six of the seven conditions. The correction is largest for equal masses and decreases with the mass ratio, which is the trend of Sec.~IV\,B. A static effective potential, as in EPT, gives the same collision integral, and therefore a single logarithm, for momentum and energy exchange between Maxwellian species, and cannot contain this dependence. Earlier studies found no significant effect of dynamic screening on the anisotropy relaxation of the one-component plasma \cite{bd17} or on electron--ion relaxation \cite{benedict17}; the present comparison concerns instead the difference between the logarithms of energy and momentum exchange between two ion species, at a logarithm of about 2.

The comparison is limited at the level of a few percent, for four reasons. First, the uncertainty of $L_{\rm fr}$ shifts all simulated factors together by 5\%. Second, the estimate averages the correction over Maxwellian distributions. With the deformed distributions of a Landau calculation in the average (Appendix~D), it is larger by 3 to 5\% at mass ratio 2, by 1 to 3\% at mass ratio 4, and by less than 1\% at mass ratio 16; since the distributions are deformed less in the simulations than in the kinetic calculations (Sec.~IV\,D), the change for the simulations is expected to be smaller. Third, because the cutoff was fixed by the friction measured at the same coupling, only the difference between the two channels enters; the terms beyond the constant of the logarithm are of relative order $g_p\ln g_p$, with the plasma parameter $g_p = q^2/(\lambda_D\bar T) = 0.17$, and are not known for either channel; beyond this order the kinetic energies of the species are no longer separately defined \cite{bs09}. Fourth, we have corrected only the rate of energy exchange; if the other elements of the linearized collision operator were left unchanged, the factors would be up to 5\% larger.

The two effects largely counteract each other at $\Gamma = 0.1$. In all seven conditions, the simulated $\tint$ lies within 7\% of the Maxwellian baseline: it is 0.96 of the baseline for equal masses, 0.96 to 1.05 at mass ratio 2, 1.04 to 1.06 at mass ratio 4, and 1.02 to 1.07 at mass ratio 16, after a lengthening by factors 1.11 to 1.21 and a shortening by factors 1.04 to 1.23. EPT is a rate equation of the same form as the baseline, with a logarithm of its own. Its relaxation times are 11 to 18\% longer than those of the baseline, whose own uncertainty from $L_{\rm fr}$ is 5\%; this accounts for most of the difference between the simulations and EPT at this coupling (Table~I). The near compensation of the two effects is not general. The lengthening grows with the Coulomb logarithm: as the coupling decreases, the binary Boltzmann calculation approaches the Landau limit, in which the deformation is larger (Sec.~IV\,D). The shortening, in contrast, is a constant added to the logarithm, so that its relative size decreases as $1/L$. At weaker coupling we therefore expect the lengthening to dominate; the present simulations do not test this.

\paragraph{Strong coupling.} At $\Gamma = 2.5$, the integral relaxation time is shorter than one plasma period for mass ratios up to 4, and no single rate describes the relaxation. The correlations between the species are expected to adjust toward the temperature of the relative motion, $T_{ab}$, which governs the cross-species correlations in a two-temperature plasma \cite{seuferling89,shaffer17}. An adjustment of the correlations is seen in the potential energy: after release, it rises when the light species is hot and falls when the heavy species is hot, by up to $0.06\,T_0$ per particle of the whole system at mass ratio 16, and it returns as $\dTh$ decays (Fig.~2). The initial direction of this exchange follows from the initial state [Eq.~(\ref{eq:c-km})].

\section{Practical use of the results}
\label{sec:use}
This section gives a step-by-step procedure for obtaining the relaxation time of a plasma of interest from its density, masses, and temperatures. It can be used without the rest of the paper. For an initial temperature ratio of 2, Table~\ref{tab:use} and Eqs.~(\ref{eq:use-gamma})--(\ref{eq:use-tau}) give the relaxation time for any conditions within the range of the simulations. The data package \cite{data} also contains tables that list the relaxation time in seconds for total ion densities from $10^{8}$ to $10^{26}$~cm$^{-3}$, at the simulated coupling strengths, for initial temperature ratios 1.14, 1.5, 2, and 5. The entries for temperature ratios other than 2 rest on the supplementary simulations of Appendix~A, which cover only some mass ratios and couplings (see Accuracy below).

\paragraph{Applicability.} The results apply to two ion species with the same charge number $Z$ and equal number densities, with mass ratios between 1 and 16, either species hot, and no magnetic field.

In a real plasma, the electrons gather slightly around each ion, which weakens the field of the ion at large distances; this is electron screening. In the simulations, the electrons are instead represented by a uniform background that neutralizes the total charge but does not move, so that only the ions screen one another. This corresponds to electrons so hot that their thermal motion keeps them from gathering around the ions. Electron screening can be neglected when it is weak compared with the screening of the ions by one another. At weak coupling, the strength of screening by a species grows with its density and charge and decreases with its temperature, and the ratio of electron to ion screening, measured by the inverse squared Debye lengths, is $\bar T/(ZT_e)$, where $T_e$ is the electron temperature and $\bar T$ the mean ion temperature defined below. The results therefore apply when $ZT_e/\bar T \gg 1$. At strong coupling ($\bar\Gamma \gtrsim 1$ below), the ions screen one another within about one interparticle spacing, $r_{\rm WS}$. Electron screening is then negligible if it acts only over much larger distances, that is, if the electron Debye length is much larger than $r_{\rm WS}$. When electron screening is not negligible, distant ions interact more weakly; since much of the temperature relaxation comes from such distant encounters, the actual relaxation time is then expected to be longer than the value obtained here, by an amount that the present simulations do not determine.

\paragraph{Input.} Specify the common charge number $Z$ of the ions, the total ion number density $n$ (both species together) in cm$^{-3}$, the masses $A_a$ and $A_b$ in atomic mass units (for example $A = 4$ for He and 16 for O), and the initial temperatures $T_a$ and $T_b$ in eV. Label the initially hotter species $a$. Let $\bar T = (T_a + T_b)/2$ be the mean temperature. Table~\ref{tab:use} was obtained for $T_a/T_b = 2$, but when expressed with the mean temperature it applies to other temperature ratios as well (see Accuracy below).

\paragraph{Procedure.} (i) Compute the coupling strength at the mean temperature,
\begin{equation}
\bar\Gamma = \frac{Z^2e^2 n^{1/3}}{\bar T} = 1.440\times10^{-7}\,\frac{Z^2\,n^{1/3}}{\bar T},
\label{eq:use-gamma}
\end{equation}
with $n$ in cm$^{-3}$ and $\bar T$ in eV, and the signed mass asymmetry
\begin{equation}
x = \frac{m_{\rm cold} - m_{\rm hot}}{m_{\rm cold} + m_{\rm hot}},
\end{equation}
which is positive when the lighter species is the hotter one ($x = 0.6$ for mass ratio $1{:}4$, $-0.6$ for $4{:}1$). The procedure is valid within the range of the table, $0.133 \le \bar\Gamma \le 3.33$ and $|x| \le 15/17$ (mass ratios up to 16).

(ii) Read the effective logarithm $\bar L$ from Table~\ref{tab:use} for the mass ratio and for the species that is hot. $\bar L$ plays the role of the Coulomb logarithm: it is the factor by which the reference time of step (iii) is divided. Interpolate $\ln\bar L$ quadratically in $\ln\bar\Gamma$ through the three entries of the column; for mass ratios between the columns, use
\begin{equation}
\ln\bar L = c_0 + c_1 \ell + c_2 \ell^2 + x\,(c_3 + c_4 \ell) + x^2(c_5 + c_6 \ell),
\label{eq:use-fit}
\end{equation}
where $\ell = \ln\bar\Gamma$ and $c_0,\dots,c_6 = -0.897$, $-1.056$, $-0.143$, $-0.094$, $0.038$, $-0.251$, $-0.084$. Equation~(\ref{eq:use-fit}) reproduces the 21 entries of the table within 5\% and is not to be used outside the stated ranges.

\begin{table}[tb]
\caption{Effective logarithm $\bar L = \bar\tau_1/\tint$ at the mean temperature, for use in Sec.~\ref{sec:use}. Columns give the mass ratio $m_{\rm hot}{:}m_{\rm cold}$. The values are those of Table~I, expressed with $\bar T$; their statistical errors are 0.4 to 1.7\%. Initial temperature ratio 2.}
\label{tab:use}
\begin{ruledtabular}
\begin{tabular}{cccccccc}
$\bar\Gamma$ & 16:1 & 4:1 & 2:1 & 1:1 & 1:2 & 1:4 & 1:16 \\
\hline
0.133 & 2.071 & 2.028 & 2.080 & 1.979 & 1.709 & 1.609 & 1.605 \\
0.667 & 0.559 & 0.598 & 0.635 & 0.634 & 0.562 & 0.505 & 0.485 \\
3.33 & 0.0731 & 0.0841 & 0.0929 & 0.0961 & 0.0839 & 0.0776 & 0.0697 \\
\end{tabular}
\end{ruledtabular}
\end{table}

(iii) Compute the reference time $\bar\tau_1$, the Landau--Spitzer relaxation time at the mean temperature for a Coulomb logarithm of unity; it carries the units, and the dimensionless factor $\bar L$ depends only on $\bar\Gamma$ and $x$,
\begin{align}
\bar\tau_1 &= \frac{3\,\bar T^{3/2}(m_a + m_b)^{3/2}}{8\sqrt{2\pi}\,n Z^4e^4\,(m_am_b)^{1/2}} \nonumber\\
&= 7.345\times10^{6}\ {\rm s}\;\frac{\bar T^{3/2}(A_a + A_b)^{3/2}}{n Z^4\,(A_aA_b)^{1/2}} ,
\label{eq:use-tau1}
\end{align}
with $\bar T$ in eV and $n$ in cm$^{-3}$.

(iv) The relaxation time is
\begin{equation}
\tau = \bar\tau_1/\bar L .
\label{eq:use-tau}
\end{equation}
It is the time integral of the normalized temperature difference, $\tint$ of Sec.~II\,D. For $\bar\Gamma \lesssim 0.7$, the temperatures follow approximately
\begin{equation}
T_{a,b}(t) = \bar T \pm \tfrac12\,[T_a(0) - T_b(0)]\,e^{-t/\tau} .
\label{eq:use-curve}
\end{equation}
Figure~1(a) and (b) compares this exponential (dotted line) with the simulated curves; an exponential fitted to the later part of the simulated curves has a time constant within about 15\% of $\tau$ (Sec.~IV\,A). Equation~(\ref{eq:use-curve}) neglects the change of potential energy during the relaxation. At $\bar\Gamma \approx 3$, the temperatures do not follow an exponential, and the shape of the curve depends on the mass ratio: for mass ratios 4 and 16, the temperature difference drops rapidly during the first half plasma period and then decays more slowly, and for smaller mass ratios it oscillates while it decays (Figs.~1 and 2). Use $\tau$ there as the overall duration of the relaxation, which is then comparable to the plasma period $t_p = 2\pi/\omega_p$, with $\omega_p = 934\ {\rm s}^{-1}\,Z\,[n\,(1/A_a + 1/A_b)]^{1/2}$; for the time dependence, consult Figs.~1 and 2 or the curves in the data package.

\paragraph{Accuracy.} We estimate a practical accuracy of 10 to 15\% for the procedure, not including the effect of electron screening discussed under Applicability. The estimate rests on the interpolation tests and on the comparisons of temperature ratios described below, which cover only some mass ratios and couplings. It has three main sources. (1) Between the tabulated $\bar\Gamma$, which are a factor of 5 apart, different interpolations differ by up to 10\%. (2) The table was obtained for an initial temperature ratio of 2. At the same mean temperature, ratios of 1.5 and 1.14 change $\tint$ by about 2\% or less for equal masses and by up to 4\% at mass ratio $1{:}4$ (Appendix~A). For a temperature ratio of 5, we use the data from the earlier code (Appendix~A) at $\Gamma = 0.05$ and 0.5, where their preparation changes $\tfit$ by 6\% or less, and compare temperature ratios 5 and 2 within these data through $\tfit$, each normalized by Eq.~(\ref{eq:use-fit}) at its own $\bar\Gamma$. At $\bar\Gamma = 0.67$ to 0.83, raising the temperature ratio from 2 to 5 changes $\bar L$ by 9\% or less, and by 12\% for mass ratio 10 with the heavy species hot ($10{:}1$). At $\bar\Gamma = 0.07$ to 0.08, Eq.~(\ref{eq:use-fit}) is extrapolated below the range of the table, solely to compare the two temperature ratios; there the relaxation is slower by 13 to 16\% with the light species hot or equal masses and faster by 6 to 13\% with the heavy species hot. (3) For mass ratios between the tabulated ones, Eq.~(\ref{eq:use-fit}) adds up to 5\%. Because the largest contributions, (1) and (2), apply in different situations, we quote their range rather than a formal sum.

\paragraph{Example.} Consider He$^+$ and O$^+$ ($Z = 1$, $A_a = 4$, $A_b = 16$), the lighter one hot, with $n = 10^{20}\ {\rm cm^{-3}}$, $T_a = 2$~eV, and $T_b = 1$~eV. H$^+$ and He$^+$ have the same mass ratio and use the same column of Table~\ref{tab:use}, but their masses give a different reference time in Eq.~(\ref{eq:use-tau1}). Then $\bar T = 1.5$~eV and $x = 0.6$. Step (i): $n^{1/3} = 4.64\times10^{6}\ {\rm cm^{-1}}$ and $\bar\Gamma = 0.446$. Step (ii): quadratic interpolation in the column $1{:}4$ gives $\bar L = 0.72$; linear interpolation gives 0.68 and Eq.~(\ref{eq:use-fit}) gives 0.76. Step (iii): $\bar\tau_1 = 7.345\times10^{6}\times 1.5^{3/2}\times 20^{3/2}/(10^{20}\times 8)\ {\rm s} = 1.51$~ps. Step (iv): $\tau = 2.1$~ps, with a spread of $\pm 6\%$ between the three evaluations of $\bar L$; this is 1.7 plasma periods ($t_p = 1.20$~ps). The value applies if $ZT_e/\bar T \gg 1$, that is, if the electron temperature is well above 1.5~eV; otherwise, the actual relaxation time is expected to be longer than this value.

\section{Conclusions}
(i) For the evaluation of EPT used here, the ratio of the simulated to the EPT integral relaxation time decreases with increasing coupling, from 0.83 to 0.95 at $\Gamma = 0.1$ to 0.47 to 0.64 at $\Gamma = 2.5$. The largest differences occur for equal masses and for mass ratio 2 with the heavy species hot. Including a modified-Enskog factor in EPT changes the absolute ratios (to 0.82 to 1.00 at $\Gamma = 0.5$) but preserves the contrast between equal masses and mass ratio 16.

(ii) For every pair of unequal masses, the relaxation is slower when the light species is hot. A rate equation gives an asymmetry of this sign, because the Landau--Spitzer time is then longer and the larger logarithm compensates this only in part. At mass ratios 2 and 4, the simulated ratio $R$ of the two relaxation times exceeds that of EPT by 0.03 to 0.12 at all three coupling strengths, whether the structure in EPT is taken at $T_{ab}$ or at $\bar T$. At mass ratio 16, $R$ lies within, or close to, the range between these two evaluations. The origin of the excess at small mass ratios is open.

(iii) At $\Gamma = 0.1$, letting the velocity distributions deform lengthens the relaxation in the Boltzmann calculation by factors of 1.11 to 1.21, relative to the same calculation with Maxwellian species; in both, the cutoff is fixed by the simulated friction. The simulations relax faster than the calculation with deformation, by factors of 1.04 to 1.23, the largest for equal masses; a first-order Lenard--Balescu estimate of dynamic screening has the same size and the same dependence on the mass ratio. The two effects largely counteract each other, so that the simulated times lie within 7\% of those of the Maxwellian calculation; EPT gives times 11 to 18\% longer than that calculation. A static effective potential gives one logarithm for momentum and energy exchange and cannot describe the dependence of the second effect on the mass ratio.

(iv) At $\Gamma = 2.5$, no single exponential describes the relaxation. For mass ratios up to 4, the fitted decay time changes by 9 to 39\% when the fitting interval is varied, whereas the integral relaxation time changes by 0.4\% or less under the same variations; for this reason the integral time is used throughout. The accompanying exchange between kinetic and potential energy starts in a direction that depends on which species is hot.

Section~\ref{sec:use} gives a self-contained procedure for obtaining the integral relaxation time in physical units for given densities, masses, and temperatures.

\section*{Data availability}
The data shown in the figures and tables, the tables of relaxation times in physical units described in Sec.~\ref{sec:use}, a comparison of the simulations with other collision models, the analysis scripts, and the codes of the kinetic calculations (the Fokker--Planck code and the Monte Carlo code of Appendix~C, and the Lenard--Balescu scripts of Appendix~D) are openly available at Zenodo \cite{data}. The molecular dynamics code is available at \url{https://github.com/plasmaJW/ccmd} \cite{ccmd}.

\begin{acknowledgments}
This material is based upon work supported by KOREA HYDRO \& NUCLEAR POWER CO., LTD (No.~2024-Tech-17), by a grant from the National Research Foundation of Korea (NRF) funded by the Korea government (MSIT) (No.~RS-2024-00337575), and by the Brain Pool program funded by the Ministry of Science and ICT through the NRF (No.~RS-2024-00409580).
\end{acknowledgments}

\appendix
\section{Simulation details}
\emph{Code versions.} The runs at $\Gamma = 0.1$ with equal masses and at $\Gamma = 2.5$ with mass ratios 1, 4, and 16 used version 43 of CCMD; all runs at $\Gamma = 0.5$, the runs with unequal masses at $\Gamma = 0.1$, and those with mass ratio 2 used version 76. The force calculation and the integrator are the same in both versions; they differ only at the level of rounding. The first public release is version 78 \cite{ccmd}. The previous code \cite{jo25}, used for the data at temperature ratio 5 described below, summed the pair forces directly over all particles and periodic images within a cutoff radius $r_{\max} = 1.5\,L$; CCMD replaces this sum by a periodic fast multipole method.

\emph{Force calculation.} The $N = 81\,920$ particles ($40\,960$ of each species) are in a cubic box of side $L = 43.43\,r_0$. The fast multipole method uses expansion order $p = 8$ and well-separation parameter 2; near images are treated explicitly and the remaining lattice through precomputed Ewald lattice sums, with a uniform neutralizing background and conducting (tinfoil) boundary conditions. Pair interactions are evaluated in single precision from exact fixed-point displacements and accumulated in double precision; the integration and all energies are in double precision. Below $r_{\min} = 0.01\,r_0$, the force is $|F| = q^2/r_{\min}^2$, with the matching continuous potential, which is linear in $r$. A pair reaches $r_{\min}$ only if its relative kinetic energy is of order $q^2/r_{\min} = 100\,\Gamma\,T_0$, that is, $10\,T_0$ at $\Gamma = 0.1$ and $250\,T_0$ at $\Gamma = 2.5$. The total energy is conserved to better than $10^{-6}$ (relative) over a production run in every case. The species kinetic energies and the pair potential energies $U_{aa}$, $U_{ab}$, $U_{bb}$ are recorded every 16 to 109 steps, depending on the case; the moments $\mm_s$ are recorded at the same interval in the runs of protocol (ii) below at $\Gamma = 0.5$ and 2.5, every 500 steps in those at $\Gamma = 0.1$, and at a coarser interval in the others.

\emph{Run length.} After release, each run lasts the longer of five relaxation times predicted by EPT and 20 plasma periods; the runs of protocol (ii) at $\Gamma = 0.1$ last 4.8 to 6.4 EPT relaxation times. For mass ratio 2, for which no EPT time was computed in advance, the run length of mass ratio 4 was used. For equal masses at $\Gamma = 2.5$, five further runs from an earlier set last only $6\,t_0$, that is, 3.8 plasma periods; they are shorter than the upper limit of the integral and are not used.

\emph{System size.} The dependence on system size was tested with $N = 327\,680$ for equal masses (11 initial states at each coupling). Relative to $N = 81\,920$, $\tint$ changed by $-0.9(5)\%$, $+1.2(1.3)\%$, and $-1.4(1.8)\%$ at $\Gamma = 0.1$, 0.5, and 2.5, and $\tfit$ by $-0.5(1.1)\%$, $+3.1(1.2)\%$, and $-0.4(1.0)\%$. At $\Gamma = 0.5$, this comparison uses configurations from protocol (i) for both sizes.

\emph{Upper limit of the integral.} The integral of Eq.~(\ref{eq:tint}) is taken directly up to $t_c = \max(5\,\tint, 8\,t_p)$, and the remainder, the integral of the fitted exponential beyond $t_c$, is $\tfit\exp(s - t_c/\tfit)$, where $s$ is the slip. The limit is $5\,\tint$ for all conditions at $\Gamma = 0.1$ and for mass ratio 16, and $8\,t_p$ (6 to $20\,\tint$) for the others. The remainder is 0.6 to 2.4\% of $\tint$ where the limit is $5\,\tint$ and 0.4\% or less elsewhere. With $4\,\tint$ or $6\,\tint$ in place of $5\,\tint$, $\tint$ changes by 0.6\% or less. With $6\,t_p$ or $10\,t_p$ in place of $8\,t_p$, it changes by 0.6 to 1.9\% for mass ratios 4 and below at $\Gamma = 2.5$ and by 0.6\% or less elsewhere. With the fitting ranges of Table~\ref{tab:fit}, it changes by 0.4\% or less, and with the value of the averaged curve at $t_c$ in place of the fitted exponential, by 0.9\% or less. The statistical errors of $\tint$ are 0.4 to 1.7\% (Table~I). If the integral is instead stopped where $\dTh$ first falls below 0.05 and the fitted exponential is used from there, $\tint$ changes by 0.6\% or less at $\Gamma = 0.1$ and for mass ratio 16 at $\Gamma = 2.5$ and by 2.4\% or less at $\Gamma = 0.5$, but it is shorter by 12\% for equal masses, 7\% at mass ratio 2, and 3\% at mass ratio 4 at $\Gamma = 2.5$, because the slowly decaying part described in Sec.~IV\,A is then omitted.

\emph{Fitted decay times.} Table~\ref{tab:fit} lists $\tfit$ and the slip of Sec.~II\,D for the main set, with the ratio $\tfit/\tint$ and the largest change of $\tfit$ when the lower end of the fitting range is moved from $\ln\dTh = -2.5$ to $-2.0$ or $-1.5$, or the upper end from $-0.3$ to $-0.5$ or $-0.7$. The change is 9\% or less at $\Gamma = 0.1$ and 0.5, and 4\% or less at $\Gamma = 2.5$ for mass ratio 16, where the slow stage extends over more than two plasma periods; for mass ratios 4 and below at $\Gamma = 2.5$, it is 9 to 39\%. Part of the difference between $\tfit$ and $\tint$ at $\Gamma = 0.1$ is present in EPT as well, whose $\tfit/\tint$ is 0.95 to 1.06 there, because the logarithm changes with the temperatures during the relaxation.

\begin{table}[tb]
\caption{Fitted decay time $\tfit$ (in $t_0$) and slip for $(T_a, T_b) = (1, 0.5)\,T_0$, with $\tint$ in plasma periods, the ratio $\tfit/\tint$, and the largest change $\delta$ of $\tfit$ (in \%) under the changes of the fitting range described in the text.}
\label{tab:fit}
\begin{ruledtabular}
\begin{tabular}{ccrlcrr}
$\Gamma$ & $m_{\rm hot}{:}m_{\rm cold}$ & $\tint/t_p$ & $\tfit$ & $\tfit/\tint$ & slip & $\delta$ \\
\hline
0.1 & $16{:}1$ & 10.69 & 126.4(19) & 1.087 & $-0.11(1)$ & 3 \\
0.1 & $4{:}1$ & 3.78 & 42.64(61) & 1.126 & $-0.15(1)$ & 9 \\
0.1 & $2{:}1$ & 2.65 & 25.77(50) & 1.062 & $-0.09(1)$ & 5 \\
0.1 & $1{:}1$ & 2.48 & 20.29(21) & 1.033 & $-0.05(1)$ & 3 \\
0.1 & $1{:}2$ & 3.23 & 31.44(47) & 1.064 & $-0.09(1)$ & 5 \\
0.1 & $1{:}4$ & 4.76 & 49.60(84) & 1.039 & $-0.04(1)$ & 1 \\
0.1 & $1{:}16$ & 13.80 & 146.5(18) & 0.977 & $+0.05(1)$ & 3 \\
\hline
0.5 & $16{:}1$ & 3.54 & 19.76(34) & 1.148 & $-0.15(1)$ & 3 \\
0.5 & $4{:}1$ & 1.15 & 5.652(76) & 1.099 & $-0.14(1)$ & 9 \\
0.5 & $2{:}1$ & 0.78 & 2.960(46) & 0.931 & $+0.04(1)$ & 4 \\
0.5 & $1{:}1$ & 0.69 & 2.359(40) & 0.962 & $+0.05(1)$ & 8 \\
0.5 & $1{:}2$ & 0.88 & 3.538(41) & 0.984 & $-0.01(1)$ & 2 \\
0.5 & $1{:}4$ & 1.36 & 6.48(11) & 1.065 & $-0.08(1)$ & $<1$ \\
0.5 & $1{:}16$ & 4.09 & 21.31(27) & 1.072 & $-0.07(1)$ & $<1$ \\
\hline
2.5 & $16{:}1$ & 2.42 & 7.126(57) & 1.351 & $-0.33(1)$ & 4 \\
2.5 & $4{:}1$ & 0.73 & 1.886(30) & 1.290 & $-0.39(1)$ & 32 \\
2.5 & $2{:}1$ & 0.48 & 0.654(30) & 0.752 & $+0.13(4)$ & 9 \\
2.5 & $1{:}1$ & 0.41 & 0.423(4) & 0.653 & $+0.40(1)$ & 13 \\
2.5 & $1{:}2$ & 0.53 & 1.058(47) & 1.098 & $-0.34(5)$ & 39 \\
2.5 & $1{:}4$ & 0.79 & 2.099(20) & 1.324 & $-0.40(1)$ & 20 \\
2.5 & $1{:}16$ & 2.54 & 7.242(77) & 1.311 & $-0.30(1)$ & 2 \\
\end{tabular}
\end{ruledtabular}
\end{table}

\emph{Equilibration protocols.} The one-temperature configurations of Sec.~II\,C are equilibrated with both species of unit mass, starting from random positions. (i) At $\Gamma = 0.1$ (equal masses) and 2.5 (mass ratios 1, 4, and 16), the system is evolved for $45\,t_p$ while the velocities of each species are rescaled to $\bar T$ every 10 steps; configurations at 20 to $40\,t_p$ are used. (ii) At $\Gamma = 0.5$, for unequal masses at $\Gamma = 0.1$, and for mass ratio 2 at $\Gamma = 2.5$, a Langevin thermostat is applied first ($100\,t_0$ at $\Gamma = 0.1$ and 0.5, $30\,t_0$ at $\Gamma = 2.5$) and is followed by evolution at constant energy, during which configurations are stored; the constant-energy stage lasts at least $155\,t_0$ at $\Gamma = 0.5$ and $300\,t_0$ at $\Gamma = 0.1$, and the configurations are accepted only if the potential energy shows no drift within two standard errors over the second half of that stage. For mass ratio 2 at $\Gamma = 2.5$, the ten configurations are taken from one constant-energy trajectory at intervals of $3\,t_0$, that is, 1.9 plasma periods of the equal-mass system.

Protocol (ii) was introduced because protocol (i) leaves long-wavelength plasma oscillations excited above their thermal level: a random start places excess potential energy in these modes, and velocity rescaling damps them slowly because two species with the same charge-to-mass ratio move together. When new velocities are assigned, this energy appears as an oscillation of the potential energy at $2\omega_p$ and is eventually converted into heat. The excess is $0.001\,T_0$ per particle at $\Gamma = 0.1$ and is not detectable at $\Gamma = 2.5$; it raises the final temperature by $0.3\%$ of the initial temperature difference at $\Gamma = 0.1$. At $\Gamma = 0.5$, it was $0.012$ to $0.02\,T_0$ per particle. Relative to protocol (ii), it lengthened $\tint$ by 5\% when the light species is hot and shortened it by 5 to 6\% when the heavy species is hot, and so raised the direction ratio $R$ of Sec.~IV\,C by 0.13 to 0.14 at mass ratios 4 and 16; for equal masses the change, $-0.3(2.0)\%$, is not significant. The released energy heats mainly the light species, whose velocities carry most of the oscillation; this slows the relaxation when the light species is hot and speeds it when it is cold. With protocol (ii), the final mean temperature equals $\bar T$ within $0.1\%$. At $\Gamma = 2.5$, the root-mean-square oscillation of the potential energy within one plasma period after release is 0.0006 to $0.0008\,T_0$ per particle for protocol (i), the same as for protocol (ii) (mass ratio 2), against 0.0012 to $0.0031\,T_0$ for protocol (i) at $\Gamma = 0.5$; the shift is therefore not detectable there. At $\Gamma = 0.1$, we repeated the unequal-mass conditions with protocol (ii) (10 initial states each). Relative to protocol (ii), protocol (i) lengthened $\tint$ by 1.1\% and 1.8\% with the light species hot (mass ratios 4 and 16) and changed it by $+0.2\%$ and $-1.4\%$ with the heavy species hot, and so raised $R$ by 0.011(16) and 0.042(18). At mass ratio 16 this is more than scaling the shift at $\Gamma = 0.5$ with the excess energy would give ($+0.01$), and the unequal-mass results at $\Gamma = 0.1$ are therefore from protocol (ii). The equal-mass condition at $\Gamma = 0.1$ was not repeated. For equal masses the released energy is shared equally by the two species on average, and at $\Gamma = 0.5$, where the excess energy is an order of magnitude larger, the shift is not significant; we therefore expect no shift beyond the statistical error of that $\tint$, 0.4\%.

\emph{Temperature ratio.} For equal masses, we also used $(T_a, T_b) = (0.9, 0.6)$ and $(0.8, 0.7)\,T_0$, which have the same $\bar T$, at $\Gamma = 0.5$ and 2.5, with configurations from protocol (i). Here $T_0$ remains the unit of the main set, the initial temperature of the hot species for $(1, 0.5)\,T_0$, so that $\Gamma$ and $\bar T = 0.75\,T_0$ are unchanged. Relative to $(1, 0.5)\,T_0$ with the same protocol, $\tint$ changed by $+2.3(1.4)\%$ and $-1.6(2.3)\%$ at $\Gamma = 0.5$ and by $+1.3(2.2)\%$ and $-1.0(2.2)\%$ at $\Gamma = 2.5$; these runs last $15\,t_0$ and $6\,t_0$, and the integral is taken to the end of the run for all three temperature pairs. The $\dTh(t)$ curves differ by at most 0.010, which is 2.3 standard errors. For mass ratio $1{:}4$, we used the same three temperature pairs at $\Gamma = 0.5$ and 2.5 with a different preparation of the positions, in which each species was held at its own temperature by a separate thermostat. Relative to $(1, 0.5)\,T_0$ with that preparation, $\tint$ changed by $-3.1(9)\%$ and $-0.2(3.4)\%$ at $\Gamma = 0.5$ and by $-2.7(2.2)\%$ and $-4.2(5.6)\%$ at $\Gamma = 2.5$.

\emph{Data at temperature ratio 5.} For the dependence on the temperature ratio (Sec.~\ref{sec:use}), which is 2 in the main set, we also use 60 simulations from our earlier work with the previous code \cite{jo25}. Their conditions differ from those of the main set: $\Gamma = 0.05$, 0.5, and 2.5; mass ratios 1, 5, and 10; and $T_a/T_b = 2$ and 5. These simulations start from positions prepared with each species held at its own temperature \cite{jo25}, so that the initial state already carries two-temperature correlations. Each physical condition was simulated twice, once with the hot species as the first species of the code and once as the second. The two runs are physically identical but independent realizations, and we take half the difference of the two as the uncertainty; the median difference in $\tfit$ is 3 to 5\%. The velocities at the end of the position-optimization procedure of Ref.~\cite{jo25} are kept at release. The preparation of Ref.~\cite{jo25} was reproduced with the present code by holding each species at its own temperature with a separate thermostat and then drawing new Maxwellian velocities. Relative to the present preparation at the same total energy, $\tint$ changes by $-0.5$ to $+2.9\%$ and $\tfit$ by $-4.6$ to $+1.5\%$ at $\Gamma = 0.1$, and $\tint$ by $+0.4$ to $+15\%$ and $\tfit$ by $-5$ to $+6\%$ at $\Gamma = 0.5$ (both with protocol (i)). At $\Gamma = 2.5$, $\tint$ changes by $+21$ to $+26\%$ and $\tfit$ by $-1$ to $+2\%$ at mass ratio 16 and $+10$ to $+13\%$ at mass ratios 1 and 4; with other fitting ranges (Table~\ref{tab:fit}), the latter range becomes $+2$ to $+27\%$. The preparation thus changes mainly the fast initial stage. We therefore use only $\tfit$ of these data, and only at $\Gamma \le 0.5$. For equal masses at $\Gamma = 2.5$, the two codes give $\tfit/t_0 = 0.398$ and 0.412 (previous code) and 0.423(4) (present).

\section{Short-time behavior after release}
This appendix derives the initial curvature of the species temperatures for the initial state of Sec.~II\,C. Let $U(\mathbf r_1,\dots,\mathbf r_N)$ be the potential energy, including the neutralizing background, and $\mathbf F_i = -\nabla_i U$ the force on particle $i$. The kinetic energy of species $s$ is $K_s = \sum_{i\in s} m_s v_i^2/2 = \tfrac32 N_s T_s$, and
\begin{gather}
\frac{dK_s}{dt} = \sum_{i\in s}\mathbf v_i\cdot\mathbf F_i ,\\
\frac{d^2K_s}{dt^2} = \sum_{i\in s}\Big[\frac{F_i^2}{m_s} - \sum_j \mathbf v_i\cdot\frac{\partial^2 U}{\partial\mathbf r_i\,\partial\mathbf r_j}\cdot\mathbf v_j\Big].
\end{gather}
We derive the result for independent Maxwellian velocities; the finite-sample corrections of Sec.~II\,C, which correlate the velocities within a species, change the averages below by a relative amount of order $1/N$. At $t = 0$, the velocities are independent of the positions and of each other, with $\langle\mathbf v_i\rangle = 0$ and $\langle\mathbf v_i\mathbf v_j\rangle = \delta_{ij}(T_i/m_i)\,\mathsf I$. The average of the first derivative therefore vanishes, and in the second derivative only the term $j = i$ survives:
\begin{equation}
\Big\langle\frac{d^2K_s}{dt^2}\Big\rangle_{t=0} = \frac{1}{m_s}\sum_{i\in s}\Big[\langle F_i^2\rangle - T_s\,\langle\nabla_i^2U\rangle\Big].
\end{equation}
Two properties of the configurations are used. First, they are drawn from equilibrium at a temperature $T_c$, so that an integration by parts over $\mathbf r_i$ with the weight $e^{-U/T_c}$ gives $\langle F_i^2\rangle = T_c\langle\nabla_i^2U\rangle$. Second, for the Coulomb interaction with a uniform background of charge density $-qn$, the potential energy satisfies $\nabla_i^2U = 4\pi q^2n - 4\pi q^2\sum_{j\ne i}\delta(\mathbf r_i - \mathbf r_j)$, where the sum includes the periodic images; the second term does not contribute, because like charges do not overlap. Hence $\langle\nabla_i^2U\rangle = 4\pi q^2 n$ for every particle, whatever the coupling strength, and
\begin{equation}
\Big\langle\frac{d^2T_s}{dt^2}\Big\rangle_{t=0} = \frac23\,\omega_s^2\,(T_c - T_s), \qquad \omega_s^2 = \frac{4\pi n q^2}{m_s}.
\label{eq:c-ts}
\end{equation}
The temperature of each species thus initially curves toward the temperature of the configurations, with a curvature set by its own mass and by its initial distance from $T_c$. In our initial states $T_c = \bar T = (T_a + T_b)/2$ and the densities are equal. Subtracting Eq.~(\ref{eq:c-ts}) for the two species gives
\begin{equation}
\dTh(t) = 1 - \frac{(\omega_p t)^2}{3} + \dots, \qquad \omega_p^2 = \frac{\omega_a^2 + \omega_b^2}{2} = \frac{2\pi n q^2}{m_{ab}},
\end{equation}
where $m_{ab}$ is the reduced mass and $\omega_p$ is the plasma frequency of the mixture defined in Sec.~II\,A, and adding them gives the mean kinetic temperature $T_m = (T_a + T_b)/2$,
\begin{equation}
\Big\langle\frac{d^2T_m}{dt^2}\Big\rangle_{t=0} = \frac{T_a - T_b}{6}\,\big(\omega_b^2 - \omega_a^2\big).
\label{eq:c-km}
\end{equation}
For equal masses, the kinetic energy has no initial curvature. For unequal masses, it decreases, and the potential energy increases, when the lighter species is the hotter one, and conversely. The reason is that the configurations are in equilibrium at $\bar T$, whereas the temperature of the relative motion, $T_{ab}$, is closer to that of the lighter species.

These expressions hold for times short compared with the time over which the force on a particle changes. At weak coupling, that time is much shorter than the plasma period, because the mean-square force is dominated by close pairs, and the quadratic regime is correspondingly short. In our simulations at $\Gamma = 2.5$, a fit to the first samples, which lie at $(\omega_p t)^2/3 \le 0.06$, gives a coefficient of 0.91 to 0.97 of $\omega_p^2/3$ for mass ratios 1, 4, and 16 in both directions. The deficit has the sign of a correction of higher order in $t$, which we have not calculated. In Fig.~2 the curves for all mass ratios coincide during the first $0.1\,t_p$. The force used in the simulations is modified only for $r < r_{\min} = 0.01\,r_0$, where the pair distribution vanishes, so that the result is not affected.

\section{Kinetic calculations}
This appendix describes the two calculations of Sec.~III\,D and the measurement of the friction that fixes the cutoff of the second.

\emph{Landau Fokker--Planck calculation.} The isotropic two-species Landau equation with a constant Coulomb logarithm is solved on a speed grid of 320 cells. In a test case with mass ratio 1.5 and temperature ratio 1.5, the relaxation times change by 0.4\% relative to a grid of 120 cells and the initial rate agrees with the Landau--Spitzer formula within 0.1\%; in the calculations reported here the total energy is conserved within 0.25\%.

\emph{Friction measurement.} The value $L_{\rm fr} = 1.89 \pm 0.10$ is interpolated in $\ln\Gamma$, to $q^2/(r_0\bar T) = 0.133$, between two measurements of the friction made with the same MD code (versions 30 and 39) at $q^2/(r_0T) = 0.083$ and 0.167. In those simulations two species of equal mass, distinguished only by a label, were given a relative drift of $0.283\,v_T$, and the decay of the drift was followed in 128 independent initial states at each coupling ($N = 40\,960$, Ewald summation, $r_{\min} = 0.01\,r_0$). The drift and its first two Sonine moments were fitted together with linear moment equations, and the diagonal element for the drift, divided by the Landau coefficient, gives the logarithms $2.47(3)$ and $1.62(1)$. We use this diagonal element because the binary calculation produces the coupling of the drift to the Sonine moments by itself; a fit of the decay of the drift alone, which includes the feedback of that coupling, gives $2.45(1)$ and $1.570(9)$ and interpolates to 1.86. The uncertainty $\pm0.10$ covers the measurement errors and the interpolation.

\emph{Monte Carlo solution.} The calculation solves the spatially homogeneous Boltzmann equation for two species with the Rutherford cross section cut off at a fixed impact parameter $b_{\max}$. Each species is represented by $N_p = 10^7$ velocities. The initial velocities are drawn from Maxwellians; the mean velocity of each species is then removed and the velocities are rescaled so that the species temperatures are exact.

\emph{Collisions.} In each time step $\Delta t$ three sets of pairs are formed by random permutation: every particle of species $a$ is paired with one particle of species $b$, and within each species the particles are paired with each other. A pair with relative velocity $\mathbf u$ collides with probability $p = n_s \pi b_{\max}^2 u\,\Delta t$, where $n_s = n/2$ is the density of one species. This gives each particle the collision rate $n_s\pi b_{\max}^2 u$ with each species. For a colliding pair, $b^2$ is drawn uniformly in $(0, b_{\max}^2)$ and the azimuth uniformly in $(0, 2\pi)$; the relative velocity is rotated by the Rutherford angle,
\begin{equation}
\cos\chi = \frac{b^2 - b_0^2}{b^2 + b_0^2}, \qquad b_0 = \frac{q^2}{m_{ab}u^2},
\end{equation}
and the velocity of the center of mass is kept. Momentum and energy are conserved in every collision. The time step is set so that $p = 0.35$ at the mean relative speed of the fastest pair type. For a fraction $1.2\times10^{-4}$ of these pairs, the calculated value of $p$ exceeds unity and is capped at 1. In a test with $10^6$ particles, reducing the time step by a factor of three changed $\tfit$ and $\tint$ by less than 1\%, the direction ratio $R$ by 0.016 or less (1.8 standard errors of that test), and the fourth moments averaged over $0.5 \le t/\tint \le 2$ by less than 0.0005 in $\mm$, for equal masses and for mass ratio 4.

\emph{Cutoff.} With $\Lambda = b_{\max}/b_0$, the momentum-transfer cross section of the cut-off Rutherford collision is proportional to $\tfrac12\ln(1+\Lambda^2)$. We write $b_{\max} = C q^2/(2\bar T)$, so that $\Lambda = C \epsilon$ with $\epsilon = m_{ab}u^2/(2\bar T)$, and fix $C$ by
\begin{equation}
\int_0^\infty e^{-\epsilon}\,\tfrac12\ln\!\left(1 + C^2\epsilon^2\right)d\epsilon = L_{\rm fr} .
\end{equation}
For $L_{\rm fr} = 1.89$ this gives $C = 10.28$, that is, $b_{\max} = 6.85\,q^2/T_0 = 0.69\,r_0$ at $\Gamma = 0.1$ and $\bar T = 0.75\,T_0$. The weight $e^{-\epsilon}$ is that of the momentum-transfer cross section times $u^3$ averaged over the Maxwellian of the relative velocity; it applies both to the friction between the species and to the exchange of energy at a small temperature difference, so that $L_{\rm fr}$ is the logarithm of both rates in that limit. Because $b_{\max}$ is a fixed length, the logarithm of each collision depends on its relative speed, and the mean logarithm changes as the temperatures change. The cutoff length is also held fixed while the total Debye length changes: since $k_D^2 \propto 1/T_a + 1/T_b$, the initial Debye length is 0.94 of its final value. Letting $b_{\max}$ follow the instantaneous total Debye length increases $\tint$ by 0.7 to 1.3\%, increases $\tfit$ by less than 1\%, changes $R$ by less than 0.008, and changes the fourth moments by 0.001 or less in $\mm$ (mass ratios 1, 4, and 16). We keep the fixed cutoff and treat these changes as a one-sided systematic error.

\emph{Analysis and units.} $\dTh(t)$ is analyzed as in Sec.~II\,D, except that $\tint$ is the integral up to nine Landau--Spitzer times, where $\dTh$ has decayed to the noise level of 0.002. The calculation uses units in which $q^2$, the density $n_s$ of one species, the mass of the light species, and $T_{\rm hot}$ are unity; a time $\tau'$ in these units corresponds to $\tau = (2\sqrt2/\Gamma^2)\,\tau'\,t_0$. As a check, the Landau--Spitzer rate for equal masses and equal temperatures, $4.727\,L_{\rm fr}$ in the units of the calculation, becomes $1.671\,\Gamma^2L_{\rm fr}/t_0$, which is the rate of Eq.~(\ref{eq:rate}). Two realizations were run for each case. The errors quoted are obtained from the differences between the two realizations, pooled over all cases: for one run, 0.22\% in $\tfit$ and 0.17\% in $\tint$. The sensitivity to $L_{\rm fr}$ was measured with runs at $L_{\rm fr} \pm 0.10$ for mass ratios 2, 4, 8, and 16: the relaxation times change by $\mp$4.3 to 5.0\% and $R$ by 0.006 or less. A separate convergence test in the particle number ($2.5\times10^5$ to $2\times10^7$ per species, 320 runs) was made for equal masses and mass ratio 4. Extrapolation in $1/N_p$ shows no bias above $5\times10^{-4}$ in the relaxation times for $N_p \ge 2\times10^6$; this test covered mass ratios up to 4. The calculation was run on graphics processing units.

\section{Correction of the logarithm by dynamic screening}
This appendix defines the corrections $\Delta L_V$ and $\Delta L_T$ used in Sec.~V. The starting point is the Lenard--Balescu collision term \cite{lenard60,balescu60}, written for distributions normalized to the density, $\int f_s\,d^3v = n_s$, in Gaussian units, so that it reduces to the Landau operator with the coefficient $2\pi q_a^2q_b^2\ln\Lambda/m_a$ when $|\varepsilon|^2 \to 1$,
\begin{multline}\label{eq:lb}
\left.\frac{\partial f_a}{\partial t}\right|_b = \frac{2q_a^2q_b^2}{m_a}\frac{\partial}{\partial\mathbf v}\cdot\int d^3k\,\frac{\mathbf k\mathbf k}{k^4}\,\frac{1}{|\varepsilon(\mathbf k,\mathbf k\cdot\mathbf v)|^2}\\
\times\int d^3v'\,\delta\bigl(\mathbf k\cdot(\mathbf v-\mathbf v')\bigr)\\
\cdot\left[\frac{1}{m_a}\frac{\partial}{\partial\mathbf v}-\frac{1}{m_b}\frac{\partial}{\partial\mathbf v'}\right]f_a(\mathbf v)f_b(\mathbf v').
\end{multline}
For Maxwellian species the dielectric function is
\begin{gather}
\varepsilon(k,\omega) = 1 + \frac{k_D^2}{k^2}\mathcal{R}(w),\\
\mathcal{R}(w) = \sum_s\frac{k_{Ds}^2}{k_D^2}\bigl[1+\zeta_sZ(\zeta_s)\bigr],\quad \zeta_s = \frac{w}{v_{Ts}},\quad w = \frac{\omega}{k},
\end{gather}
with $k_{Ds}^2 = 4\pi n_sq_s^2/T_s$, $k_D^2 = \sum_sk_{Ds}^2$, and $Z$ the plasma dispersion function. Setting $|\varepsilon|^{-2} = 1$ and cutting the integral at $k_D$ gives the Landau operator, in which the integral over the magnitude of $\mathbf k$ is $\ln(k_{\max}/k_D)$.

\emph{Integral over the magnitude of $\mathbf k$.} The delta function is $\delta(\hat{\mathbf k}\cdot\mathbf u)/k$ with $\mathbf u = \mathbf v - \mathbf v'$, so for a fixed direction $\hat{\mathbf k}$ the phase velocity $w = \hat{\mathbf k}\cdot\mathbf v$ does not depend on $k$, and the integral over $k$ is
\begin{equation}
I(w) = \int_0^{k_{\max}}\frac{k^3\,dk}{|k^2+k_D^2\mathcal{R}(w)|^2}.
\end{equation}
Writing $a = k_D^2\mathcal{R} = |a|e^{i\varphi}$ and $x = k^2$, the integrand is $\tfrac12\,x/[(x+a)(x+a^*)] = \tfrac12\,[a/(x+a) - a^*/(x+a^*)]/(a-a^*)$. Integrating to $X = k_{\max}^2 \gg |a|$ gives $\tfrac12[\ln X - (a\ln a - a^*\ln a^*)/(a-a^*)]$, and with $a\ln a - a^*\ln a^* = 2i|a|(\sin\varphi\,\ln|a| + \varphi\cos\varphi)$ and $a - a^* = 2i|a|\sin\varphi$,
\begin{gather}
I(w) = \ln\frac{k_{\max}}{k_D} + G(w),\\
G(w) = -\tfrac12\ln|\mathcal{R}(w)| - \tfrac12\,\varphi\cot\varphi,\quad \varphi = \arg \mathcal{R}(w).
\end{gather}
Dynamic screening thus changes the logarithm by $G(w)$ for each direction and velocity. Static Debye screening corresponds to $\mathcal{R} = 1$, for which $G = -\tfrac12$.

\emph{Weights.} Because of $\delta(\hat{\mathbf k}\cdot\mathbf u)$, $\hat{\mathbf k}$ lies on the circle perpendicular to $\mathbf u$, where $\hat{\mathbf k}\cdot\mathbf v = \hat{\mathbf k}\cdot\mathbf v' = w$; the integral over this circle carries a factor $1/u$. For two Maxwellians of equal temperature $T$ with a small relative flow $\mathbf V_a - \mathbf V_b$ along $\hat{\mathbf x}$, the bracket in Eq.~(\ref{eq:lb}) contracted with $\hat{\mathbf k}$ equals $\hat{\mathbf k}\cdot(\mathbf V_a-\mathbf V_b)f_af_b/T$, and the momentum moment contributes another factor $\hat{\mathbf k}$; the weight is $(\hat{\mathbf k}\cdot\hat{\mathbf x})^2/u$. For two Maxwellians without flow and with a small temperature difference, the same bracket equals $w\,(1/T_b - 1/T_a)f_af_b$, and the energy moment contributes another factor $w$; the weight is $w^2/u$. Hence
\begin{equation}
\Delta L_V = \frac{\langle G(w)\,(\hat{\mathbf k}\cdot\hat{\mathbf x})^2/u\rangle}{\langle(\hat{\mathbf k}\cdot\hat{\mathbf x})^2/u\rangle},\qquad
\Delta L_T = \frac{\langle G(w)\,w^2/u\rangle}{\langle w^2/u\rangle},
\end{equation}
where the average is over pairs of velocities drawn from the two Maxwellians and over $\hat{\mathbf k}$ on the circle. We evaluate it by Monte Carlo integration ($2\times10^6$ pairs, 8 directions each; statistical error 0.002). $\Delta L_T$ is the long-distance (dielectric) contribution to the energy exchange rate of Refs.~\cite{bps05,bs09} [Eq.~(11) of Ref.~\cite{bs09}], measured from a sharp cutoff at the total Debye wave number $k_D$: in their notation, $\Delta L_T = \ln(k_D/\kappa_e) + (1+\xi)^{3/2}(-\tfrac12 + \Delta)$ with $\xi = T_I m_e/(T_e m_I)$ (their $x$), where $e$ and $I$ denote the light and the heavy species. Our values reproduce their $\Delta$ for mass ratios 0.02 to 0.1 and temperature ratios 0.5 to 10 (their Fig.~2) within 0.005. For a heavy species, $\Delta \to 0$ and $\Delta L_T \to \ln(k_D/\kappa_e) - \tfrac12$, which is their sum-rule result: the heavy species does not contribute to the screening of the energy exchange.

\emph{Connection to binary collisions.} The cutoff $k_{\max}$ removes the divergence at short distances, where the binary-collision operator is correct. Matching the two descriptions \cite{gould67,bps05} (for coupled modes in the energy exchange see Refs.~\cite{dharma98,vorberger09,benedict12,dd09}) eliminates $k_{\max}$ to first order in the inverse logarithm: the logarithms of the energy exchange and of the friction are $L_T = L_{\rm sharp} + \Delta L_T$ and $L_V = L_{\rm sharp} + \Delta L_V$, where $L_{\rm sharp}$ is the binary logarithm cut off sharply at the Debye length. The values are given in Table~\ref{tab:lb}.
$F$ is the factor omitted by the calculation of Appendix~C, whose cutoff reproduces the friction for equal masses, $L_V(1) = L_{\rm fr}$. For unequal temperatures, the same weights apply with the instantaneous temperatures in the dielectric function, and $\Delta L_T$ depends on which species is hot: at the start of the relaxation from $(1, 0.5)\,T_0$, it is $+0.164$ for equal masses, $+0.070$ and $+0.013$ for mass ratio 4, and $+0.033$ and $-0.200$ for mass ratio 16 (light and heavy species hot). $F_2$ is obtained by integrating the rate equation for Maxwellian species with the logarithm of the binary calculation at the instantaneous $T_{ab}$, once with and once without the correction $\Delta L_T - \Delta L_V(1)$ and the change of the Debye length during the relaxation, which the fixed cutoff of the binary calculation omits. For mass ratios up to 4, $F_2$ equals $F$ within 2\%; for mass ratios 8 and 16, the two directions differ.

\emph{Deformed distributions.} The weights above are those of Maxwellian species. When the distributions are deformed, the weight of each phase velocity $w$ changes, and with it the average of $G(w)$. We evaluated this average with the distributions of an isotropic two-species Landau calculation, in place of Maxwellians of the same temperatures. This is a separate calculation made for this test, in which the logarithm of each pair depends on its relative speed; the Landau calculation of Appendix~C uses a constant logarithm. Averaged over the relaxation from $(1, 0.5)\,T_0$ with the weight $\dTh\,dt$, the logarithm of the energy exchange increases by 2.8\% (light species hot) and 4.7\% (heavy species hot) at mass ratio 2, by 0.9\% and 2.6\% at mass ratio 4, and by 0.8\% or less in magnitude at mass ratio 16; for mass ratios between 1 and 2 the increase is 4 to 6\%. The change grows during the relaxation, as the deformation develops. It is not included in $F$ and $F_2$.

\end{document}